\documentclass[showpacs,floatfix,superscriptaddress]{revtex4}
\usepackage{graphicx}
\usepackage{multirow}
\usepackage{tabularray}
\usepackage{epsfig}
\usepackage{bm}
\usepackage{float}
\usepackage{placeins}
\usepackage[utf8]{inputenc}
\usepackage{amssymb}
\usepackage{float}
\usepackage{amsmath}
\usepackage{dcolumn}
\usepackage{latexsym}
\usepackage{subfig}
\usepackage{amsthm}
\usepackage{array}
\usepackage{framed}
\usepackage{cancel}
\usepackage[colorlinks]{hyperref}
\usepackage[usenames,dvipsnames]{color}
\hypersetup{
     breaklinks=true,
    pdfstartview={FitH},    
    colorlinks=true,       
    linkcolor=blue,          
    citecolor=red,        
    filecolor=magenta,      
    urlcolor=blue,           
    anchorcolor=green,      
    linktocpage=true
}

\def\doi{http://doi.org}

\begin{document}

\title{Orbital Dynamics and Thermal Disk Emission
in a Parity-Violating Conformal Kerr Spacetime}

\author{Mohammad Hassani}
\email[]{Mohammad.hassanei@gmail.com}
\author{Sara Saghafi}
\email[]{s.saghafi@umz.ac.ir}
\author{Kourosh Nozari}
\email[]{knozari@umz.ac.ir (Corresponding Author)}
\affiliation{Department of Theoretical Physics, Faculty of Science, University of Mazandaran,\\
P. O. Box 47416-95447, Babolsar, Iran}

\begin{abstract}
We investigate rotational diagnostics, circular
timelike geodesics, and thermal accretion-disk
properties in a parity-violating conformal-Kerr
spacetime. The deformation is specified by the
dimensionless coupling
$\varepsilon=\alpha/(M\Lambda)^4$, retaining
the full position dependence of the seed
Pontryagin invariant. The ZAMO angular velocity
and ZAMO-based radius of gyration remain
exactly Kerr-like at fixed coordinates,
whereas the locally measured static-observer
Lense--Thirring precession scales with the
inverse square root of the conformal factor.
We construct off-equatorial circular orbits
by solving radial and polar equilibrium
simultaneously and determine their coupled
meridional stability.
Opposite coupling signs produce equatorially
reflected orbital surfaces, while the
corresponding orbital frequencies and local
thermal profiles remain unchanged under the
adopted symmetric emission assumptions.
For $a/M=0.7$,
increasing $\varepsilon$ from $0$ to $0.5$
moves the inner stability boundary from
$r_{\rm ISCO}/M\simeq3.393128$ to $3.415523$,
with an orbital displacement of approximately
$0.9132^\circ$ from the equatorial plane.
The binding-energy diagnostic
$1-\widetilde E_{\rm ISCO}$ decreases from
$0.103605$ to $0.103314$.
Using a stationary, radiatively efficient
thin-disk approximation on the curved
orbital surface, we derive the flux from
energy and angular-momentum balance with
a zero-torque inner boundary and the
appropriate induced measure.
At fixed $a/M=0.7$, increasing the deformation
coupling from $\varepsilon=0$ to $0.5$ reduces
the maxima of the local radiative flux,
effective temperature, and emitted
Killing-energy profile by approximately
$0.970\%$, $0.243\%$, and $0.207\%$,
respectively, within the adopted thin-disk
approximation.
Kerr recovery, orbital equilibrium,
numerical convergence, and integrated
energy accounting provide consistency
checks. These conditional thermal
predictions distinguish invariant
geometric quantities from
deformation-sensitive disk properties;
they do not include photon capture
or observer-dependent radiation transfer
and do not establish observational
detectability.

\vspace{12 pt}

\end{abstract}

\maketitle

\enlargethispage{\baselineskip}
\tableofcontents

\section{Introduction}\label{1}

\begingroup

General relativity (GR) provides a successful
description of gravitational phenomena over
a wide range of scales, including light
deflection, orbital precession, compact
objects, and gravitational radiation
\cite{51,52}.
Nevertheless, the behavior of gravity at
high curvature and its relationship to
quantum physics motivate the investigation
of extensions of the Einstein--Hilbert
framework. Black-hole environments provide
a useful setting for studying such extensions
because their geometry controls both the
motion of matter and the propagation of
radiation.

Symmetries offer a systematic way to
organize possible modifications of
gravitational dynamics \cite{01}.
Parity violation is particularly interesting
because it permits interactions that
distinguish opposite spatial orientations.
It must, however, be distinguished from
violation of the combined charge-conjugation,
parity, and time-reversal transformation
(CPT), and from violation of local Lorentz
symmetry \cite{02}.
These are different properties of a theory;
parity violation alone does not establish
that CPT or Lorentz symmetry is broken.
Cosmological CPT-violating interactions
and their possible connections with
baryogenesis and polarization rotation
have been investigated
\cite{38,39,40}, but those mechanisms
are not assumed in the present work.

A second distinction concerns the symmetry
of the field equations and that of an
individual solution.
The Einstein--Hilbert gravitational action
is parity invariant, whereas a particular
spacetime need not possess every symmetry
of its underlying theory.
Likewise, absence of equatorial reflection
symmetry in a metric is a property of that
geometry and should not be used,
independently of its field equations,
to infer fundamental parity violation.
In this paper, the theoretical construction
and the reflection properties of the
resulting rotating solution are specified
separately.

Parity-sensitive gravitational interactions
have been investigated in several
frameworks, including Chern--Simons
constructions and teleparallel models
\cite{09,10,11,12,04,06,07,20}.
Their physical content and consistency
conditions depend on the particular action,
field content, background, and approximation.
Higher derivatives can introduce additional
degrees of freedom with pathological kinetic
properties, but their presence does not
automatically imply an instability or
prevent recovery of GR at low energies.
Instabilities have been identified in
specific parity-violating models
\cite{14,05}, while other constructions
use constraints or degeneracy conditions
to avoid additional ghost degrees of
freedom \cite{15,16}.
Parity-dependent gravitational-wave
propagation, post-Newtonian effects,
and related tests have also been studied
\cite{17,21,22,23,25}.
These results motivate examining concrete
models rather than assigning universal
properties to all parity-violating
theories.

The geometry considered here is the
conformal-Kerr solution introduced by
Tahara et al.\ \cite{18}.
Their construction applies an invertible,
curvature-dependent conformal transformation
to the Kerr metric and to the
Einstein--Hilbert action.
Invertibility preserves the number of
propagating gravitational degrees of freedom
in the vacuum construction.
The resulting rotating metric is an exact
vacuum solution of the transformed theory;
it is not asserted to solve the vacuum
Einstein equations of GR.
The dependence of the conformal factor
on the seed Pontryagin invariant introduces
a parity-sensitive interaction and can
break the equatorial reflection symmetry
of the geometry.
The invariant
$\mathcal P(r,\theta;M,a)$ is a prescribed
curvature function, rather than an
independent black-hole parameter.
We characterize the deformation by
$\varepsilon=\alpha/(M\Lambda)^4$.

The conformal relation makes this geometry
particularly useful for separating
unchanged quantities from deformation-sensitive
dynamics. Unparametrized null geodesics
are preserved, whereas timelike geodesics
can differ from Kerr.
Tahara et al.\ already investigated
off-equatorial circular timelike orbits
and their stability \cite{18}.
Neither the metric nor the existence
of these displaced circular orbits is
introduced as a new result here.
Furthermore, the vacuum degree-of-freedom
argument does not establish the consistency
of arbitrary matter couplings.
Following the prescribed-background
approach, we assume minimal coupling
to the physical metric and neglect
matter backreaction, while retaining
the matter-coupling limitations discussed
in Refs.~\cite{18,26}.

Rotational gravitational effects provide
additional diagnostics of the spacetime.
Frame dragging has several related but
distinct descriptions, including the
angular velocity of zero-angular-momentum
observers and the precession of gyroscopes
\cite{35,53,54,55,56}.
In the weak-field regime, the rotational
gyroscope-precession frequency scales
as $J/r^3$, with an angular dependence
set by the orientation relative to the
source spin \cite{41,42,43}.
LAGEOS and Gravity Probe B provide
important experimental tests in the
Earth's gravitational field
\cite{49,50}.
Relativistic orbital and rotational
effects have also been investigated
in stellar dynamics and rotating
backgrounds \cite{45,46,47,48},
while parity-violating corrections
have been considered in specific
post-Newtonian and axion-related
frameworks \cite{57,58}.
For the present conformal-Kerr family,
the ZAMO angular velocity is exactly
unchanged at fixed coordinates, whereas
the locally measured static-observer
precession generally changes.
The relevant observer domain must be
specified before interpreting either
quantity.

Accretion supplies a complementary
connection between orbital dynamics
and radiation. The standard thin-disk
description developed by Shakura and
Sunyaev \cite{ShakuraSunyaev1973} and
the relativistic conservation-law
treatment of Page and Thorne \cite{64}
relate angular-momentum transport,
orbital energy release, and locally
emitted flux under specified assumptions.
Rotational effects can also influence
disk orientation and radiative features
\cite{27,32,34}.
Thin-disk signatures in dynamical
Chern--Simons gravity have previously
been investigated by Harko et al.\
\cite{31}.
Consequently, the general proposal
that parity-violating gravity can
affect disk radiation is already
established.

For a reflection-asymmetric geometry,
an equatorial geodesic disk cannot
simply be assumed.
The polar equilibrium condition is
as important as the radial one, and
the resulting circular-orbit surface
can have the form
$\theta=\theta_{\rm d}(r)$.
Related work by Chen and Pu
\cite{ChenPu2024} has investigated
disk images and emission-line profiles
in a different reflection-asymmetric
black-hole geometry.
Their results further demonstrate that
the broad connection between reflection
asymmetry and disk emission is not,
by itself, a new contribution.
The question addressed here is more
specific: how do the stable orbital
surface, its induced measure, and
the associated energy and angular-momentum
balance determine thermal disk profiles
in the particular conformal-Kerr
spacetime?

The conformal-Kerr geometry therefore provides
a useful setting in which to separate changes
in photon trajectories from changes in the
emitting matter: unparametrized null geodesics
remain Kerr-like, while timelike circular
orbits and their stable inner boundary can
change. We investigate how this modified
source geometry enters the thermal
energy budget and distinguish quantities
that identify the direction of reflection
breaking from thermal profiles that remain
unchanged under coupling reversal.

Our contribution is a conditional
thin-surface thermal calculation tied
to the corrected circular-geodesic
structure of this background.
We solve radial and polar equilibrium
simultaneously, identify the first loss
of coupled meridional stability on
the outer connected prograde branch,
and evaluate the corresponding
specific energy and angular momentum.
We then formulate the vertically
integrated conservation equations on
the curved orbital surface, impose
a zero-torque inner boundary, and
calculate the local thermal flux,
effective temperature, and emitted
Killing-energy distribution.
The numerical implementation is checked
against Kerr recovery, exact conformal
identities, orbital equilibrium,
integration-grid refinement, and
the integrated energy budget.

We further distinguish the signed
orbital displacement associated with
reflection breaking from changes in
reflection-even quantities.
Reversing $\varepsilon$ maps the
circular-orbit surface to its
equatorially reflected counterpart:
$\theta_{\rm d}(r;-\varepsilon)
=\pi-\theta_{\rm d}(r;\varepsilon)$.
The signed displacement
$\Delta\theta_{\rm d}
=\theta_{\rm d}-\pi/2$
therefore reverses sign, whereas the
corresponding orbital frequencies,
energies, and angular momenta remain
unchanged.
Under identical accretion conditions
and the adopted symmetric emission
prescription, the local flux,
effective temperature, and emitted
Killing-energy profiles are also
unchanged under coupling reversal.
Thus, the displacement identifies
the direction of reflection breaking
relative to the adopted orientation,
while the thermal profiles characterize
deformation effects without determining
their sign.
This distinction does not by itself
establish an observational detection
of parity violation.

For the illustrative case $a/M=0.7$
and $\varepsilon=0.5$, the stable
inner radius increases by approximately
$0.660\%$ relative to Kerr, while the
peak thermal flux decreases by
approximately $0.970\%$ within the
adopted disk approximation.
The small changes distinguish the
geometric deformation from the much
stronger interpretation of readily
observable discrimination.
The present calculation does not
include a complete viscous or vertical
disk solution, an atmosphere model,
photon capture, or an observer-dependent
transfer function.
Accordingly, the emitted thermal
profiles are not presented as measured
spectra or observational constraints.
We also examine the ZAMO-based radius
of gyration as a geometric consistency
check and distinguish its conformally
invariant contours from fluid
equipotential surfaces \cite{29,30}.

The paper is organized as follows.
Section~\ref{PVG} introduces the
conformal-Kerr geometry and examines
ZAMO frame dragging and static-observer
Lense--Thirring precession.
Section~\ref{STSaCoMoTP} develops the
conserved quantities and constructs
the off-equatorial circular-orbit
families.
Section~\ref{EffectivePotential}
discusses the two-dimensional effective
potential, coupled stability boundary,
and binding-energy diagnostic.
Section~\ref{SRPPVgravity} presents
the thin-surface thermal model and
its flux, effective temperature,
and emitted Killing-energy profiles.
Section~\ref{SVZS} examines the
geometric von Zeipel construction
and its distinction from fluid
equilibrium surfaces.
Section~VII summarizes the results
and their limitations.

\endgroup

\section{Parity Violation Gravity}\label{PVG}
\subsection{Parity Violating Metric}\label{sSPVM01}

\begingroup

An invertible, curvature-dependent conformal transformation
provides a method for constructing gravitational theories and
their exact solutions from a seed theory. When applied to the
Einstein--Hilbert action, an invertible transformation preserves
the number of propagating gravitational degrees of freedom.
This construction therefore generates a higher-derivative
vacuum theory without introducing additional Ostrogradsky
degrees of freedom \cite{26}. We consider the transformation
\begin{equation}\label{conformaltransformation}
\begin{aligned}
\bar g_{\mu\nu}[g]
&=\Omega(\mathcal C,\mathcal P)\,g_{\mu\nu},
\\
\mathcal C
&\equiv
\mathcal W^{\alpha\beta\gamma\delta}
\mathcal W_{\alpha\beta\gamma\delta}
\\
&=
R^{\alpha\beta\gamma\delta}R_{\alpha\beta\gamma\delta}
-2R^{\alpha\beta}R_{\alpha\beta}
+\frac{1}{3}R^2,
\\
\mathcal P
&\equiv
\frac{1}{2}\epsilon^{\alpha\beta\gamma\delta}
R^{\mu\nu}{}_{\alpha\beta}R_{\mu\nu\gamma\delta}
\\
&=
\frac{1}{2}\epsilon^{\alpha\beta\gamma\delta}
\mathcal W^{\mu\nu}{}_{\alpha\beta}
\mathcal W_{\mu\nu\gamma\delta}.
\end{aligned}
\end{equation}
Here, all unbarred curvature tensors and contractions are
constructed from the seed metric $g_{\mu\nu}$.
The quantity $\mathcal C$ is the quadratic Weyl invariant,
whereas $\mathcal P$ is the Pontryagin curvature pseudoscalar.
The tensor $\epsilon^{\alpha\beta\gamma\delta}$ is the
four-index Levi--Civita tensor associated with $g_{\mu\nu}$,
rather than the numerical alternating symbol. We adopt
signature $(-,+,+,+)$ and fix the spacetime orientation
by the sign of the explicit Kerr expression for
$\mathcal P$ given below. Reversing the orientation reverses
the sign of $\mathcal P$; the same physical conformal factor
is then obtained by reversing the sign of $\alpha$.

The conformal factor $\Omega$ must be positive and the
transformation must be invertible. The seed and transformed
curvature invariants satisfy
\begin{equation}\label{eq:PV-invariant-transformation}
\bar{\mathcal C}=\Omega^{-2}\mathcal C,
\qquad
\bar{\mathcal P}=\Omega^{-2}\mathcal P.
\end{equation}
Consequently, local invertibility requires
\begin{equation}\label{eq:PV-invertibility}
1-\frac{2\mathcal C}{\Omega}
\frac{\partial\Omega}{\partial\mathcal C}
-\frac{2\mathcal P}{\Omega}
\frac{\partial\Omega}{\partial\mathcal P}
\neq 0.
\end{equation}
When this condition holds, the inverse transformation can
be written as
\begin{equation}\label{eq:PV-inverse-transformation}
\begin{aligned}
g_{\mu\nu}[\bar g]
&=
\bar\Omega(\bar{\mathcal C},\bar{\mathcal P})
\,\bar g_{\mu\nu},
\\
\bar\Omega(\bar{\mathcal C},\bar{\mathcal P})
&=
\bigl[\Omega(\mathcal C,\mathcal P)\bigr]^{-1},
\end{aligned}
\end{equation}
where $\mathcal C$ and $\mathcal P$ on the right-hand side
are understood as functions of the barred invariants
obtained by inverting
Eq.~\eqref{eq:PV-invariant-transformation}.
Thus, $\bar\Omega$ is the inverse conformal factor expressed
in terms of the physical metric; it is not obtained by
simply replacing $\mathcal P$ with $\bar{\mathcal P}$ in
the forward transformation.

Tahara et al.\ used this construction to obtain an exact
rotating black-hole solution in a parity-violating metric
theory \cite{18}. Up to boundary terms, the transformed
Einstein--Hilbert action and the particular conformal
factor considered here are
\begin{equation}\label{PVgravityaction}
\begin{aligned}
S[\bar g]
&\equiv S_{\rm EH}[g[\bar g]]
\\
&=
\frac{M_{\rm Pl}^{2}}{2}
\int d^{4}x\,\sqrt{-\bar g}\,
\left[
\bar\Omega\,\bar R
+\frac{3}{2\bar\Omega}
\bar\nabla^{\lambda}\bar\Omega\,
\bar\nabla_{\lambda}\bar\Omega
\right],
\\
\Omega(\mathcal P)
&=
1+\tanh\!\left(
\frac{\alpha\mathcal P}{\Lambda^{4}}
\right).
\end{aligned}
\end{equation}
Here, $M_{\rm Pl}$ is the reduced Planck mass,
$\bar R$ and $\bar\nabla$ are constructed from
$\bar g_{\mu\nu}$, and $\bar g=\det(\bar g_{\mu\nu})$.
The quantity $\bar\Omega$ depends on the curvature of
the physical metric through the inverse transformation
and is not an independent scalar field.
For this choice of $\Omega$, the transformation is
invertible for finite $\mathcal P$ \cite{18}.

Applying the transformation to the vacuum Kerr solution
generates an exact vacuum solution of the transformed
theory. This procedure does not assert that the transformed
metric solves the vacuum Einstein equations of general
relativity. In Boyer--Lindquist coordinates
$(t,r,\theta,\varphi)$, its line element is
\begin{equation}\label{PVM}
\begin{aligned}
d\bar s^{2}
={}&
-\Omega(r,\theta)\frac{\Delta}{\rho^{2}}
\left(dt-a\sin^{2}\theta\,d\varphi\right)^{2}
\\
&+\Omega(r,\theta)\frac{\rho^{2}}{\Delta}\,dr^{2}
+\Omega(r,\theta)\rho^{2}\,d\theta^{2}
\\
&+\Omega(r,\theta)\frac{\sin^{2}\theta}{\rho^{2}}
\left[a\,dt-(r^{2}+a^{2})\,d\varphi\right]^{2},
\end{aligned}
\end{equation}
where
\begin{equation}\label{PVParametr}
\begin{aligned}
\rho^{2}
&=r^{2}+a^{2}\cos^{2}\theta,
\\
\Delta
&=r^{2}-2Mr+a^{2},
\\
\Omega(r,\theta)
&=
1+\tanh\!\left[
\frac{\alpha\mathcal P(r,\theta;M,a)}
{\Lambda^{4}}
\right].
\end{aligned}
\end{equation}
The Pontryagin invariant entering this explicit solution
is evaluated on the \emph{seed Kerr metric}, and is
\begin{equation}\label{eq:PV-Kerr-Pontryagin}
\begin{aligned}
\mathcal P(r,\theta;M,a)
={}&
-\frac{96aM^{2}r\cos\theta}
{\left(r^{2}+a^{2}\cos^{2}\theta\right)^{6}}
\\
&\times
\left(r^{2}-3a^{2}\cos^{2}\theta\right)
\left(3r^{2}-a^{2}\cos^{2}\theta\right).
\end{aligned}
\end{equation}
The corresponding invariant of the physical metric is
$\bar{\mathcal P}=\Omega^{-2}\mathcal P$ and must be
distinguished from the seed quantity in
Eq.~\eqref{eq:PV-Kerr-Pontryagin}.

We use geometrized units $G=c=1$.
The parameter $M>0$ is the black-hole mass expressed
as a length, and $a=J/M$ is the angular momentum per
unit mass, also with dimensions of length.
The coupling $\alpha$ is dimensionless, while
$\Lambda$ is a positive mass scale, expressed as an
inverse length in the conformal factor.
Accordingly, $\mathcal P$ has dimensions of
length$^{-4}$.
For comparisons between geometries, it is convenient
to introduce
\begin{equation}\label{eq:PV-dimensionless-coupling}
\varepsilon
\equiv
\frac{\alpha}{(M\Lambda)^{4}},
\qquad
\Omega(r,\theta)
=
1+\tanh\!\left[
\varepsilon M^{4}\mathcal P(r,\theta;M,a)
\right].
\end{equation}
The symbol $\varepsilon$ denotes the deformation
coupling and is distinct from the Levi--Civita tensor
$\epsilon^{\alpha\beta\gamma\delta}$.

We consider the subextremal black-hole domain
$|a|<M$ and the exterior region
\begin{equation}\label{eq:PV-exterior-domain}
r>r_{+},
\qquad
r_{+}=M+\sqrt{M^{2}-a^{2}},
\qquad
0<\theta<\pi.
\end{equation}
The symmetry axis is treated by a regular limiting
procedure. For finite argument, $0<\Omega<2$.
The Kerr metric is recovered when $\varepsilon=0$,
and the Schwarzschild metric is recovered when $a=0$,
because the seed Pontryagin invariant then vanishes.
The numerical values of $a/M$ and $\varepsilon$
used in each calculation are specified with the
corresponding results.

The quantity $\mathcal P(r,\theta;M,a)$ is therefore
a position-dependent curvature invariant, not an
independent adjustable black-hole parameter.
In the accretion calculations, we vary the spin
and deformation coupling while evaluating
$\mathcal P$ locally throughout the computational
domain. The full coordinate dependence of
$\Omega(r,\theta)$ must be retained when calculating
metric derivatives. Defining
$X=\varepsilon M^{4}\mathcal P$, these derivatives
satisfy
\begin{equation}\label{eq:PV-conformal-derivatives}
\begin{aligned}
\partial_i\Omega
&=
\varepsilon M^{4}\operatorname{sech}^{2}X\,
\partial_i\mathcal P,
\\
\partial_i\partial_j\Omega
&=
\varepsilon M^{4}\operatorname{sech}^{2}X\,
\partial_i\partial_j\mathcal P
\\
&\quad
-2(\varepsilon M^{4})^{2}
\operatorname{sech}^{2}X\,\tanh X\,
(\partial_i\mathcal P)(\partial_j\mathcal P),
\qquad i,j\in\{r,\theta\}.
\end{aligned}
\end{equation}
In particular,
\begin{equation}\label{eq:PV-equatorial-invariant}
\mathcal P(r,\pi/2)=0,
\qquad
\left.\partial_{\theta}\mathcal P\right|_{\theta=\pi/2}
=\frac{288aM^{2}}{r^{7}}.
\end{equation}
Thus, although $\Omega=1$ on the equatorial plane,
its polar derivative generally does not vanish.
The metric must consequently be differentiated
before imposing an angular restriction or an
orbital surface.

For the test-particle and accretion analysis, we
assume that matter couples minimally to the physical
metric $\bar g_{\mu\nu}$ and neglect its gravitational
backreaction on the vacuum background.
The associated test particles therefore follow
timelike geodesics of $\bar g_{\mu\nu}$.
This assumption does not establish that the full
matter-coupled theory is ghost-free.
As discussed in Ref.~\cite{18}, matter couplings
can spoil the degeneracy responsible for the
absence of additional Ostrogradsky modes in the
vacuum theory. The present treatment is therefore
restricted to a prescribed-background,
low-density approximation; establishing the
validity of a complete matter-coupled effective
theory requires a separate analysis.

\endgroup

\subsection{Frame Dragging}\label{sSFD}

\begingroup

The rotation of a gravitating source affects the motion
of local inertial frames relative to the asymptotic
reference frame. This phenomenon is commonly referred
to as frame dragging. Its analogy with magnetic effects
generated by electric currents motivates the
gravitoelectromagnetic description of rotational
gravitational effects \cite{27}. In a stationary,
axisymmetric spacetime, a useful characterization is
the angular velocity of a zero-angular-momentum observer
(ZAMO). This angular velocity should be distinguished
from the precession frequency of a gyroscope, which
is considered in the following subsection.

In coordinates adapted to the stationary and axial
Killing vectors, the line element contains the mixed
term $2\bar g_{t\varphi}\,dt\,d\varphi$.
For a circular observer at fixed $r$ and $\theta$,
the four-velocity can be written as
\[
u^\mu=u^t(1,0,0,\omega).
\]
The condition of zero covariant angular momentum is
\[
u_\varphi
=
u^t\left(
\bar g_{t\varphi}
+\omega\bar g_{\varphi\varphi}
\right)=0.
\]
Consequently, the ZAMO angular velocity, measured with
respect to the asymptotically normalized coordinate
time $t$, is \cite{36}
\begin{equation}\label{FrameDragging01}
\omega(r,\theta)
\equiv
\frac{d\varphi}{dt}
=
-\frac{\bar g_{t\varphi}}
{\bar g_{\varphi\varphi}}.
\end{equation}
The ZAMO condition does not require the observer to
follow a geodesic; maintaining fixed $r$ and $\theta$
generally requires acceleration. Furthermore, the
presence of a mixed metric component describes the
stationary rotational geometry and should not itself
be interpreted as evidence for fundamental
parity violation.

Expanding the line element in Eq.~\eqref{PVM} gives
\begin{equation}\label{eq:FD-metric-components}
\begin{aligned}
\bar g_{t\varphi}
&=
-\Omega(r,\theta)
\frac{2Mar\sin^2\theta}{\rho^2},
\\
\bar g_{\varphi\varphi}
&=
\Omega(r,\theta)\frac{\sin^2\theta}{\rho^2}
\left[
(r^2+a^2)^2-a^2\Delta\sin^2\theta
\right].
\end{aligned}
\end{equation}
In particular, the coefficient multiplying
$dt\,d\varphi$ in the expanded line element is
$2\bar g_{t\varphi}$, rather than
$\bar g_{t\varphi}$.

Substituting these components into
Eq.~\eqref{FrameDragging01}, the common conformal
factor cancels exactly:
\begin{equation}\label{FrameDragging02}
\begin{aligned}
\omega(r,\theta)
&=
-\frac{\Omega(r,\theta)g^{\rm Kerr}_{t\varphi}}
{\Omega(r,\theta)g^{\rm Kerr}_{\varphi\varphi}}
\\
&=
\frac{2Mar}
{(r^2+a^2)^2-a^2\Delta\sin^2\theta}
\\
&=
\omega_{\rm Kerr}(r,\theta).
\end{aligned}
\end{equation}
This equality holds at the same Boyer--Lindquist
coordinates and the same values of $M$ and $a$.
It is independent of the deformation coupling
$\varepsilon$ and does not require a weak-deformation
expansion. The expression on the symmetry axis is
understood as a continuous limit, since the
azimuthal coordinate degenerates there.

For the black-hole exterior, $r>r_+$, the denominator
of Eq.~\eqref{FrameDragging02} is positive.
Accordingly, the sign of $\omega$ agrees with
the sign of $a$: for $a>0$, the ZAMO rotates in
the positive azimuthal direction. At large radii,
\[
\omega(r,\theta)
=
\frac{2Ma}{r^3}
\left[
1+O\!\left(\frac{a^2}{r^2}\right)
\right].
\]
The exterior limit at the outer horizon is finite
and independent of $\theta$:
\begin{equation}\label{eq:FD-horizon-limit}
\lim_{r\to r_+^+}\omega(r,\theta)
=
\frac{a}{r_+^2+a^2}
=
\frac{a}{2Mr_+}.
\end{equation}
This is the angular velocity of the horizon
generator. The limiting value does not imply
the existence of a timelike stationary ZAMO
on the horizon itself.

\begin{figure*}[htbp]
\centering
\includegraphics[width=\textwidth]
{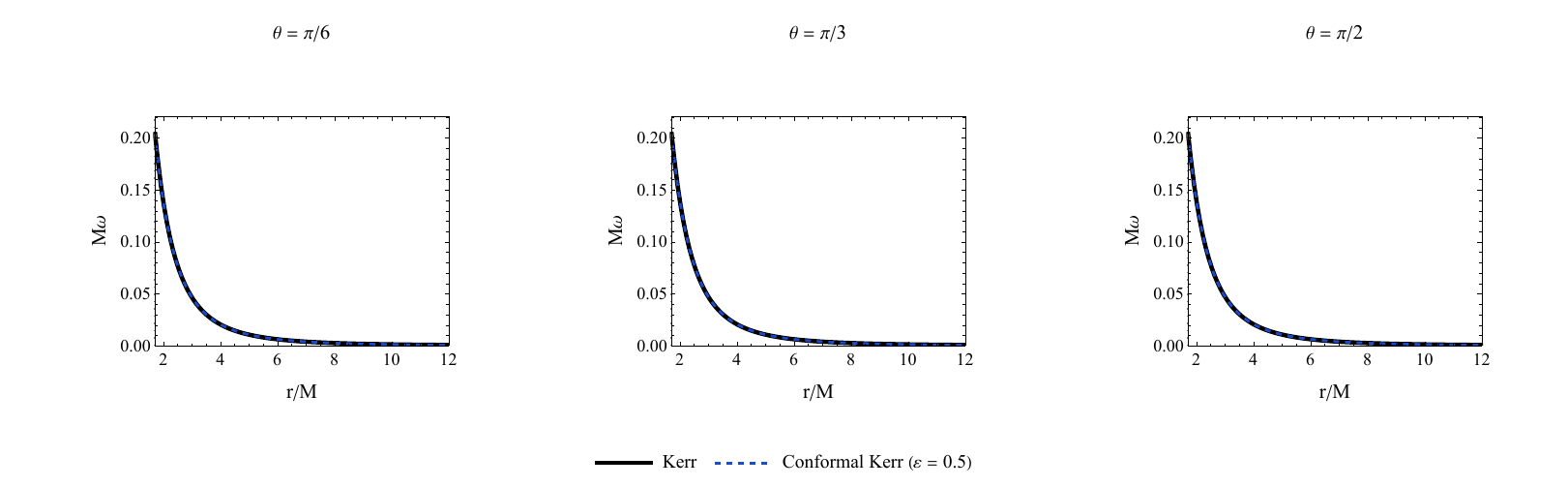}
\caption{
Dimensionless ZAMO angular velocity $M\omega$
as a function of $r/M$ for $a/M=0.7$, at
$\theta=\pi/6$, $\pi/3$, and $\pi/2$
from left to right.
The solid black curves represent Kerr and the
dashed blue curves represent the conformal-Kerr
metric with $\varepsilon=0.5$.
The two curves coincide exactly in every panel;
the displayed value of $\varepsilon$ is illustrative
because $\omega$ is independent of this coupling.
Only the exterior region $r>r_+$ is plotted.
The vertical dotted line marks
$r_+/M=1+\sqrt{1-(a/M)^2}$.
}
\label{Frme_Dragging}
\end{figure*}

Figure~\ref{Frme_Dragging} illustrates the exact
agreement between the Kerr and conformal-Kerr
ZAMO angular velocities. For the selected positive
spin, $\omega$ decreases toward zero at large
radius and approaches a finite positive value
as the outer horizon is approached.
There is no exterior sign reversal or
deformation-dependent displacement of a divergence
in this quantity.

The cancellation in Eq.~\eqref{FrameDragging02}
provides a consistency check on the metric
implementation. It does not establish that the
two geometries are physically equivalent:
proper distances, proper-time measurements,
gyroscope precession, and massive-particle
dynamics must be examined separately.
In particular, equality at fixed coordinates
should not be confused with a comparison at
fixed proper distance or along different
circular-orbit surfaces.

\endgroup

\subsection{Lense--Thirring Precession Frequency}
\label{sSLTPF}

\begingroup

Lense--Thirring precession describes the rotational
contribution to the precession of a gyroscope in the
gravitational field of a rotating source.
Rotational precession also plays an important role
in the dynamics of accretion disks \cite{53}.
In geometrized units, the leading weak-field
expression is
\begin{equation}\label{WFLTPF01}
\boldsymbol{\Omega}_{\rm LT}
=
\frac{1}{r^3}
\left[
3\left(\boldsymbol J\cdot\widehat{\boldsymbol r}\right)
\widehat{\boldsymbol r}
-\boldsymbol J
\right],
\end{equation}
where $\boldsymbol J$ is the angular momentum of
the source. For
$\boldsymbol J=J\widehat{\boldsymbol z}$, this
expression becomes
\[
\boldsymbol{\Omega}_{\rm LT}
=
\frac{J}{r^3}
\left(
2\cos\theta\,\widehat{\boldsymbol r}
+\sin\theta\,\widehat{\boldsymbol\theta}
\right).
\]
On the positive rotation axis, its magnitude is
$2J/r^3$. This weak-field expression should be
distinguished from the exact strong-field
precession considered below.

We consider a gyroscope carried by a static observer,
whose worldline follows the stationary Killing field
$\xi^\mu_{(t)}=(\partial_t)^\mu$:
\begin{equation}\label{eq:LT-static-observer}
u^\mu
=
\frac{\delta^\mu_t}{\sqrt{-\bar g_{tt}}}.
\end{equation}
Such observers remain at fixed $(r,\theta,\varphi)$
and generally require acceleration. They exist only
where $\bar g_{tt}<0$. The precession considered here
is the standard static-observer precession relative
to the stationary spatial frame \cite{52}; it is
not the orbital nodal-precession frequency or the
ZAMO angular velocity.

For the metric in Eq.~\eqref{PVM}, the precession
vector can be expressed in the coordinate basis as
\begin{equation}\label{LTPFeff01}
\begin{aligned}
\bar{\boldsymbol{\Omega}}_{\rm LT}
=
\frac{1}{2\sqrt{-\bar g}}
\Bigg[
&
\left(
\bar g_{t\varphi,r}
-\frac{\bar g_{t\varphi}}{\bar g_{tt}}
\bar g_{tt,r}
\right)\partial_\theta
\\
-&
\left(
\bar g_{t\varphi,\theta}
-\frac{\bar g_{t\varphi}}{\bar g_{tt}}
\bar g_{tt,\theta}
\right)\partial_r
\Bigg].
\end{aligned}
\end{equation}
The determinant must be evaluated for the physical
metric. Since
$\bar g_{\mu\nu}=\Omega(r,\theta)g^{\rm Kerr}_{\mu\nu}$
in four dimensions,
\begin{equation}\label{eq:LT-determinant}
\sqrt{-\bar g}
=
\Omega^2(r,\theta)
\sqrt{-g_{\rm Kerr}}
=
\Omega^2(r,\theta)\rho^2\sin\theta,
\end{equation}
for $0<\theta<\pi$.

The coordinate components and the locally measured
magnitude are related by
\begin{equation}\label{LTPFeff02}
\begin{aligned}
\bar{\boldsymbol{\Omega}}_{\rm LT}
&=
\bar\Omega^r_{\rm LT}\partial_r
+\bar\Omega^\theta_{\rm LT}\partial_\theta,
\\
\left|\bar{\boldsymbol{\Omega}}_{\rm LT}\right|^2
&=
\bar g_{rr}\left(\bar\Omega^r_{\rm LT}\right)^2
+
\bar g_{\theta\theta}
\left(\bar\Omega^\theta_{\rm LT}\right)^2.
\end{aligned}
\end{equation}
In the radial--polar plane, the corresponding
orthonormal components are
\begin{equation}\label{LTPFNPC01}
\begin{aligned}
\bar{\boldsymbol{\Omega}}_{\rm LT}
&=
\bar\Omega^{\hat r}_{\rm LT}\,
\widehat{\boldsymbol r}
+
\bar\Omega^{\hat\theta}_{\rm LT}\,
\widehat{\boldsymbol\theta},
\\
\bar\Omega^{\hat r}_{\rm LT}
&=
\sqrt{\bar g_{rr}}\,
\bar\Omega^r_{\rm LT},
\\
\bar\Omega^{\hat\theta}_{\rm LT}
&=
\sqrt{\bar g_{\theta\theta}}\,
\bar\Omega^\theta_{\rm LT}.
\end{aligned}
\end{equation}
These are physical components in an orthonormal
frame, rather than components in a new coordinate
system.

To evaluate Eq.~\eqref{LTPFeff01}, note that
\begin{equation}\label{eq:LT-derivative-cancellation}
\begin{aligned}
&
\partial_i\bar g_{t\varphi}
-\frac{\bar g_{t\varphi}}{\bar g_{tt}}
\partial_i\bar g_{tt}
\\
&\qquad =
\Omega
\left[
\partial_i g^{\rm Kerr}_{t\varphi}
-\frac{g^{\rm Kerr}_{t\varphi}}
{g^{\rm Kerr}_{tt}}
\partial_i g^{\rm Kerr}_{tt}
\right],
\qquad i\in\{r,\theta\}.
\end{aligned}
\end{equation}
The derivatives of the conformal factor cancel
inside this combination. Together with
Eq.~\eqref{eq:LT-determinant}, this gives
\[
\bar\Omega^i_{\rm LT}
=
\Omega^{-1}\Omega^i_{{\rm LT},{\rm Kerr}},
\qquad i\in\{r,\theta\}.
\]
Defining
\[
F(r,\theta)
\equiv \rho^2-2Mr,
\]
the coordinate components are
\begin{equation}\label{PVLTeff01}
\begin{aligned}
\bar\Omega^r_{\rm LT}
&=
\frac{2aMr\Delta\cos\theta}
{\Omega(r,\theta)(\rho^2)^2 F(r,\theta)},
\\
\bar\Omega^\theta_{\rm LT}
&=
\frac{
aM(r^2-a^2\cos^2\theta)\sin\theta
}{
\Omega(r,\theta)(\rho^2)^2 F(r,\theta)
}.
\end{aligned}
\end{equation}
Using
$\bar g_{rr}=\Omega\rho^2/\Delta$ and
$\bar g_{\theta\theta}=\Omega\rho^2$,
the orthonormal precession vector becomes
\begin{equation}\label{LTPEFFiNPC01}
\begin{aligned}
\bar{\boldsymbol{\Omega}}_{\rm LT}
=
\frac{aM}{
\sqrt{\Omega(r,\theta)}
(\rho^2)^{3/2}F(r,\theta)}
\Big[
&
2r\sqrt{\Delta}\cos\theta\,
\widehat{\boldsymbol r}
\\
&+
(r^2-a^2\cos^2\theta)\sin\theta\,
\widehat{\boldsymbol\theta}
\Big].
\end{aligned}
\end{equation}
Consequently,
\begin{equation}\label{eq:LT-physical-magnitude}
\begin{aligned}
\left|\bar{\boldsymbol{\Omega}}_{\rm LT}\right|
={}&
\frac{|a|M}{
\sqrt{\Omega(r,\theta)}
(\rho^2)^{3/2}F(r,\theta)}
\\
&\times
\sqrt{
4r^2\Delta\cos^2\theta
+
(r^2-a^2\cos^2\theta)^2\sin^2\theta
},
\end{aligned}
\end{equation}
where $F>0$ in the static-observer domain.
Both orthonormal components and their magnitude
therefore satisfy
\begin{equation}\label{eq:LT-conformal-scaling}
\begin{aligned}
\bar\Omega^{\hat i}_{\rm LT}
&=
\Omega^{-1/2}
\Omega^{\hat i}_{{\rm LT},{\rm Kerr}},
\qquad \hat i\in\{\hat r,\hat\theta\},
\\
\left|\bar{\boldsymbol{\Omega}}_{\rm LT}\right|
&=
\Omega^{-1/2}
\left|\boldsymbol{\Omega}_{{\rm LT},{\rm Kerr}}\right|.
\end{aligned}
\end{equation}
These relations are exact for the stated
static-observer precession prescription.

\begin{figure*}[htbp]
\centering
\subfloat[
Radial orthonormal component.
\label{Radial_Component_of_LTPF01}
]{
\includegraphics[width=0.48\textwidth]
{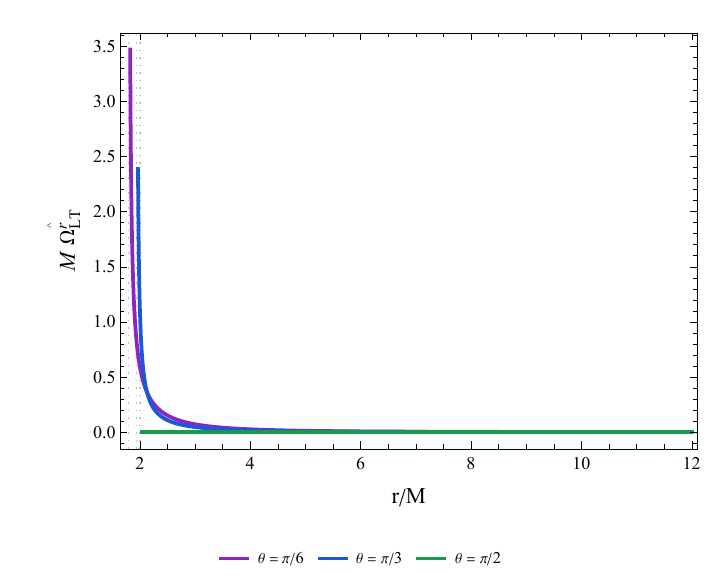}
}
\hfill
\subfloat[
Polar orthonormal component.
\label{Angular_Component_of_LTPF01}
]{
\includegraphics[width=0.48\textwidth]
{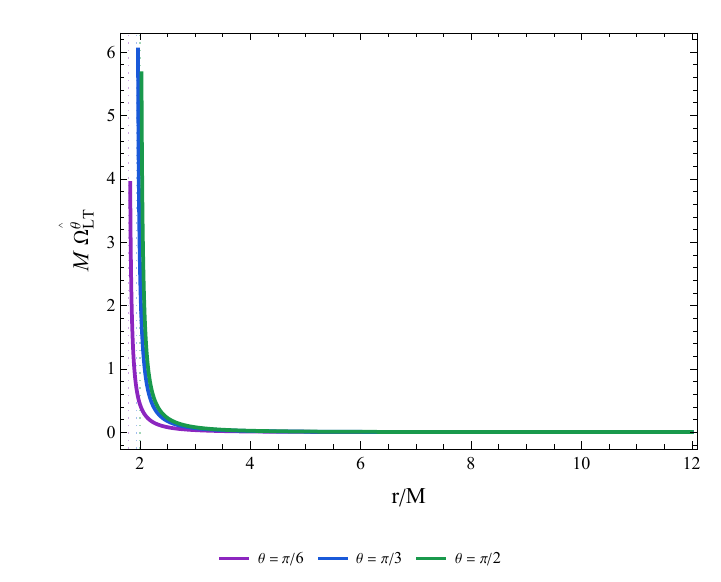}
}
\caption{
Dimensionless orthonormal components
$M\bar\Omega^{\hat r}_{\rm LT}$ and
$M\bar\Omega^{\hat\theta}_{\rm LT}$
for the conformal-Kerr metric with
$a/M=0.7$ and $\varepsilon=0.5$.
The curves correspond to
$\theta=\pi/6$, $\pi/3$, and $\pi/2$.
The full seed invariant
$\mathcal P(r,\theta;M,a)$ is evaluated locally.
Each curve is restricted to its static-observer
domain $r>r_{\rm s}(\theta)$.
Dotted vertical lines of the corresponding colors
mark the stationary-limit boundaries.
The plotted curves begin at
$r=r_{\rm s}(\theta)+0.03M$.
}
\label{Plot_of_LTPF01}
\end{figure*}

Figure~\ref{Plot_of_LTPF01} displays the locally
measured components rather than coordinate
components.
The radial component vanishes on the equatorial
plane because it is proportional to $\cos\theta$.
The polar component vanishes in the symmetry-axis
limit because it is proportional to $\sin\theta$;
it is generally nonzero on the equator.
At large radius, Eq.~\eqref{LTPEFFiNPC01}
recovers Eq.~\eqref{WFLTPF01}, with $J=Ma$,
since $\Omega\to1$.

The domain of the static observers is determined by
\begin{equation}\label{eq:LT-static-boundary}
\begin{aligned}
\bar g_{tt}
&=
-\Omega(r,\theta)\frac{F(r,\theta)}{\rho^2}
<0,
\\
r&>r_{\rm s}(\theta),
\\
r_{\rm s}(\theta)
&=
M+\sqrt{M^2-a^2\cos^2\theta}.
\end{aligned}
\end{equation}
For a finite, regular, positive conformal factor,
this boundary is at the same coordinate location
as in Kerr. It must be distinguished from the
outer event horizon,
$r_+=M+\sqrt{M^2-a^2}$, and from the Kerr ring
locus $\rho^2=0$ at $r=0$, $\theta=\pi/2$.
Away from the symmetry axis, $r_{\rm s}>r_+$.

\begin{figure}[htbp]
\centering
\includegraphics[width=0.95\linewidth]
{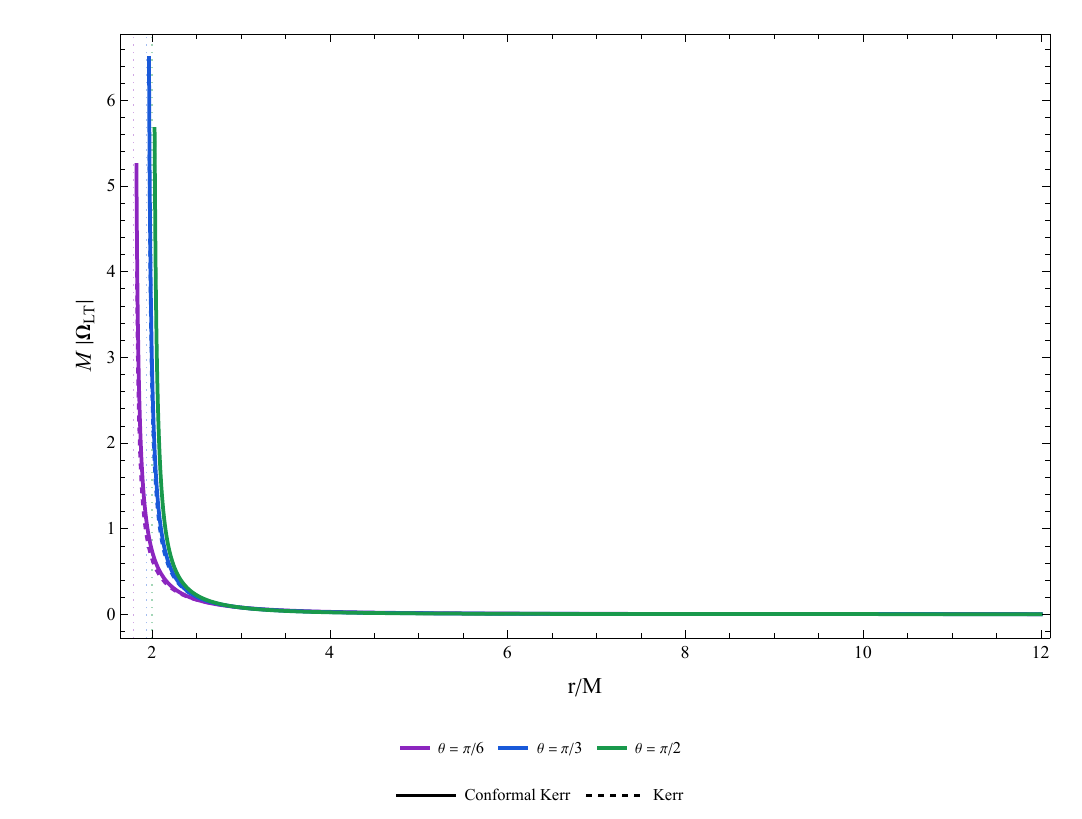}
\caption{
Dimensionless static-observer precession magnitude
$M|\boldsymbol{\Omega}_{\rm LT}|$
for Kerr and conformal Kerr, with
$a/M=0.7$ and $\varepsilon=0.5$.
Colors distinguish
$\theta=\pi/6$, $\pi/3$, and $\pi/2$.
Dashed curves represent Kerr and solid curves
represent conformal Kerr.
The dotted vertical lines mark the corresponding
stationary-limit boundaries.
Each curve is plotted only for
$r\geq r_{\rm s}(\theta)+0.03M$.
On the equator, the two curves coincide because
$\mathcal P(r,\pi/2)=0$ and $\Omega(r,\pi/2)=1$.
}
\label{Plot_of_LTPF_PV_Kerr_Gravity_01}
\end{figure}

Figure~\ref{Plot_of_LTPF_PV_Kerr_Gravity_01}
illustrates the conformal rescaling of the
static-observer precession magnitude for the
metric introduced in Ref.~\cite{18}.
At a fixed exterior point, the precession is
enhanced relative to Kerr when $\Omega<1$ and
suppressed when $\Omega>1$.
On the equatorial plane, the static-observer
precession agrees exactly with Kerr, even though
the polar derivative of the conformal factor
need not vanish there.

For nonzero spin and fixed
$0<\theta<\pi$, the magnitude diverges as the
stationary-limit surface is approached from
the static region. This divergence reflects
the limiting behavior of the specified static
observers; it does not identify a curvature
singularity or a displacement of the event
horizon. Since the conformal factor is finite
and positive there, it rescales the magnitude
without moving this boundary.
Accordingly, a shift of the divergence to a
different radius is not a distinguishing
prediction of this conformal deformation.

\endgroup

\section{Space-time symmetries and the constants of motion
of the test particle in parity-violating gravity}
\label{STSaCoMoTP}

\subsection{Parity-violating space-time symmetries
and Killing vectors}
\label{PVSTSaKV}

\begingroup

We consider the motion of a massive test particle
minimally coupled to the physical metric
$\bar g_{\mu\nu}$ in Eq.~\eqref{PVM}, neglecting
the particle's gravitational backreaction.
The metric components depend on the coordinates
$r$ and $\theta$, but are independent of
$t$ and $\varphi$. The spacetime is therefore
stationary and axisymmetric, admitting invariance
under the transformations
$t\rightarrow t+\mathrm{constant}$ and
$\varphi\rightarrow\varphi+\mathrm{constant}$.
Axisymmetry should not be confused with spherical
symmetry, which is generally absent for a rotating
black hole.

In coordinates $(t,r,\theta,\varphi)$ adapted to
these symmetries, the corresponding Killing
vectors are \cite{40}
\begin{equation}\label{KillingVector01}
\begin{aligned}
\xi^\mu_{(t)}
&=(1,0,0,0),
\\
\xi^\mu_{(\varphi)}
&=(0,0,0,1).
\end{aligned}
\end{equation}
For an affinely parametrized geodesic, contraction
of the four-momentum with a Killing vector yields
a conserved quantity. In particular, the stationary
and axial Killing vectors generate the conserved
energy and axial angular momentum.

Let $m$ denote the constant rest mass of the
particle and let
\[
u^\mu=\frac{dx^\mu}{d\tau},
\qquad
p^\mu=mu^\mu,
\qquad
p_\mu=m\bar g_{\mu\nu}u^\nu,
\]
where $\tau$ is proper time and a dot denotes
$d/d\tau$. With signature $(-,+,+,+)$,
the four-velocity satisfies
\[
\bar g_{\mu\nu}u^\mu u^\nu=-1.
\]
We use the geodesic Lagrangian per unit rest mass,
\[
\mathcal L
=
\frac{1}{2}
\bar g_{\mu\nu}\dot x^\mu\dot x^\nu.
\]
Its canonical momenta are
$\partial\mathcal L/\partial\dot x^\mu
=u_\mu=p_\mu/m$ and must be distinguished from
the physical momenta $p_\mu$.

The Euler--Lagrange equations and the independence
of the metric from $t$ and $\varphi$ give
\begin{equation}\label{CoM}
\begin{aligned}
\frac{d}{d\tau}
\left(
\frac{\partial\mathcal L}{\partial\dot x^\mu}
\right)
-
\frac{\partial\mathcal L}{\partial x^\mu}
&=0,
\\[2pt]
\widetilde E
\equiv
-\frac{p_t}{m}
=-u_t
&=
-\left(
\bar g_{tt}\dot t
+\bar g_{t\varphi}\dot\varphi
\right),
\\
\widetilde L
\equiv
\frac{p_\varphi}{m}
=u_\varphi
&=
\bar g_{t\varphi}\dot t
+\bar g_{\varphi\varphi}\dot\varphi,
\\
\frac{d\widetilde E}{d\tau}
&=0,
\qquad
\frac{d\widetilde L}{d\tau}=0.
\end{aligned}
\end{equation}
Here, $\widetilde E$ is the specific energy and
$\widetilde L$ is the specific axial angular
momentum. In geometrized units, $\widetilde E$
is dimensionless and $\widetilde L$ has dimensions
of length. The total conserved quantities are
$m\widetilde E=-p_t$ and
$m\widetilde L=p_\varphi$.

Solving the two linear relations in
Eq.~\eqref{CoM} for $\dot t$ and $\dot\varphi$,
and defining
\[
D(r,\theta)
\equiv
\bar g_{t\varphi}^{\,2}
-\bar g_{tt}\bar g_{\varphi\varphi},
\]
we obtain
\begin{equation}\label{tdot01}
\dot t
=
\frac{
\widetilde E\,\bar g_{\varphi\varphi}
+\widetilde L\,\bar g_{t\varphi}
}{
D(r,\theta)
},
\end{equation}
and
\begin{equation}\label{phidot}
\dot\varphi
=
-\frac{
\widetilde E\,\bar g_{t\varphi}
+\widetilde L\,\bar g_{tt}
}{
D(r,\theta)
}.
\end{equation}
For the conformal-Kerr metric,
\begin{equation}\label{eq:CoM-determinant-block}
D(r,\theta)
=
\Omega^2(r,\theta)\Delta\sin^2\theta.
\end{equation}
Thus, $D>0$ in the exterior region $r>r_+$,
away from the symmetry axis. Equations
\eqref{tdot01} and \eqref{phidot} hold at
general $(r,\theta)$ and do not require
equatorial or circular motion.

Although the metric restricted to
$\theta=\pi/2$ coincides with the Kerr metric,
the equatorial plane is not generally a
geodesically invariant plane in this spacetime.
For a trajectory to remain at a fixed polar
angle, its polar geodesic equation must also
be satisfied. In particular, for a circular
trajectory with $\dot r=\dot\theta=0$,
this condition is
\begin{equation}\label{eq:CoM-polar-equilibrium}
\partial_\theta\bar g_{tt}\,\dot t^2
+
2\partial_\theta\bar g_{t\varphi}\,
\dot t\dot\varphi
+
\partial_\theta\bar g_{\varphi\varphi}\,
\dot\varphi^2
=0.
\end{equation}
The full metric must be differentiated before
evaluating this condition on a proposed
orbital plane.

Indeed, the Kerr metric has vanishing polar
derivatives on the equator, whereas the
conformal factor satisfies
\begin{equation}\label{eq:CoM-equatorial-gradient}
\begin{aligned}
\left.\Omega\right|_{\theta=\pi/2}
&=1,
\\
\left.\partial_\theta\Omega\right|_{\theta=\pi/2}
&=
\varepsilon M^4
\left.
\partial_\theta\mathcal P
\right|_{\theta=\pi/2}
\\
&=
\frac{288\varepsilon aM^6}{r^7}.
\end{aligned}
\end{equation}
For a normalized timelike circular trajectory
on the equator, the left-hand side of
Eq.~\eqref{eq:CoM-polar-equilibrium}
therefore reduces to
\begin{equation}\label{eq:CoM-equatorial-condition}
\begin{aligned}
&
\left.
\left(
\partial_\theta\bar g_{tt}\,\dot t^2
+
2\partial_\theta\bar g_{t\varphi}\,
\dot t\dot\varphi
+
\partial_\theta\bar g_{\varphi\varphi}\,
\dot\varphi^2
\right)
\right|_{\theta=\pi/2}
\\
&\qquad =
-\left.
\partial_\theta\ln\Omega
\right|_{\theta=\pi/2}.
\end{aligned}
\end{equation}
This expression is generally nonzero when
$\varepsilon a\neq0$. Consequently, an
equatorial circular trajectory cannot generally
be treated as a freely falling timelike orbit.
One must instead determine the appropriate
off-equatorial circular orbits or introduce
an explicitly specified nongravitational force
that maintains equatorial motion.
Setting $\theta=\pi/2$ before differentiating
the metric would incorrectly remove this
polar contribution.

The conserved quantities
$\widetilde E$ and $\widetilde L$ characterize
individual geodesics and provide the first
integrals for their temporal and azimuthal
motion. With the stationary Killing vector
normalized at spatial infinity,
$\widetilde E$ is the conserved energy per
unit rest mass associated with asymptotic
time translations; it is not generally the
energy measured by a local observer.
Similarly, $\widetilde L$ is the conserved
axial angular momentum per unit rest mass.
These first integrals must be supplemented
by the radial and polar equations of motion
and the four-velocity normalization condition.

\endgroup
\subsection{Specific energy, specific angular momentum,
and angular velocity}\label{ELOmega}

\begingroup

The conserved specific energy $\widetilde E$ and
specific axial angular momentum $\widetilde L$
provide first integrals for timelike geodesic motion.
For circular geodesics, these quantities and the
orbital angular velocity are determined by the
metric and the chosen orbital branch.
Their radial profiles enter the conservation
equations used to construct relativistic accretion
models. However, a sequence of circular geodesics
does not, by itself, describe the dissipative
evolution of accreting matter.

We consider circular trajectories at fixed
$r$ and $\theta$, with four-velocity
\[
u^\mu
=
u^t(1,0,0,\Omega_{\rm orb}),
\qquad
\Omega_{\rm orb}
\equiv \frac{d\varphi}{dt}.
\]
Here, $\Omega_{\rm orb}$ is defined using the
asymptotically normalized coordinate time $t$
and is distinct from the conformal factor
$\Omega(r,\theta)$ and the ZAMO angular velocity
$\omega$.

The radial geodesic equation gives the familiar
quadratic expression
\begin{equation}\label{AngularVelocity01}
\Omega_{{\rm orb},\pm}(r,\theta)
=
\frac{
-\bar g_{t\varphi,r}
\pm
\sqrt{
(\bar g_{t\varphi,r})^2
-\bar g_{tt,r}\bar g_{\varphi\varphi,r}
}
}{
\bar g_{\varphi\varphi,r}
},
\end{equation}
when $\bar g_{\varphi\varphi,r}\neq0$ and the
discriminant is nonnegative.
This expression is a necessary radial-equilibrium
condition; it does not independently establish
a circular geodesic.

Both the radial and polar equations must hold:
\begin{equation}\label{AngularVelocity02}
\begin{aligned}
\mathcal F_r
&\equiv
\partial_r\bar g_{tt}
+2\Omega_{\rm orb}\partial_r\bar g_{t\varphi}
+\Omega_{\rm orb}^2
\partial_r\bar g_{\varphi\varphi}
=0,
\\
\mathcal F_\theta
&\equiv
\partial_\theta\bar g_{tt}
+2\Omega_{\rm orb}\partial_\theta\bar g_{t\varphi}
+\Omega_{\rm orb}^2
\partial_\theta\bar g_{\varphi\varphi}
=0.
\end{aligned}
\end{equation}
All metric derivatives are evaluated before
restricting the metric to an orbital surface.
At each radius, we solve these two equations
for $\theta_{\rm d}(r)$ and
$\Omega_{\rm orb}(r)$.

For $a>0$, we select the prograde branch connected
continuously to equatorial prograde Kerr orbits.
In the Kerr limit,
\begin{equation}\label{eq:orbit-Kerr-limit}
\theta_{\rm d}(r)=\frac{\pi}{2},
\qquad
\Omega_{\rm orb}^{\rm Kerr}
=
\frac{\sqrt M}{r^{3/2}+a\sqrt M}.
\end{equation}
The branch is followed by continuous variation
of the deformation coupling and radius.
Its existence, timelike character, and stability
are checked rather than assumed.

Define
\[
\mathcal N
\equiv
-\bar g_{tt}
-2\bar g_{t\varphi}\Omega_{\rm orb}
-\bar g_{\varphi\varphi}\Omega_{\rm orb}^2.
\]
An admissible timelike circular orbit requires
$\mathcal N>0$. We choose the future-directed
solution $u^t=\mathcal N^{-1/2}>0$.
The conserved specific energy is then
\begin{equation}\label{Enegry01}
\widetilde E
=
-\frac{
\bar g_{tt}
+\bar g_{t\varphi}\Omega_{\rm orb}
}{
\sqrt{\mathcal N}
}.
\end{equation}
To express this result in terms of the seed
Kerr metric, define
\[
\mathcal N_{\rm K}
\equiv
-g^{\rm Kerr}_{tt}
-2g^{\rm Kerr}_{t\varphi}\Omega_{\rm orb}
-g^{\rm Kerr}_{\varphi\varphi}
\Omega_{\rm orb}^2.
\]
Since $\mathcal N=\Omega\mathcal N_{\rm K}$,
Eq.~\eqref{Enegry01} becomes
\begin{equation}\label{Energy02}
\widetilde E(r)
=
-\left.
\sqrt{\Omega(r,\theta)}
\frac{
g^{\rm Kerr}_{tt}
+g^{\rm Kerr}_{t\varphi}\Omega_{\rm orb}
}{
\sqrt{\mathcal N_{\rm K}}
}
\right|_{\theta=\theta_{\rm d}(r)}.
\end{equation}
The orbital angular velocity in this expression
is the solution of Eq.~\eqref{AngularVelocity02},
not an independently assigned Kerr value.

Similarly, the specific axial angular momentum is
\begin{equation}\label{AngularMomentum01}
\widetilde L
=
\frac{
\bar g_{t\varphi}
+\bar g_{\varphi\varphi}\Omega_{\rm orb}
}{
\sqrt{\mathcal N}
},
\end{equation}
or, equivalently,
\begin{equation}\label{AngularMomentum02}
\widetilde L(r)
=
\left.
\sqrt{\Omega(r,\theta)}
\frac{
g^{\rm Kerr}_{t\varphi}
+g^{\rm Kerr}_{\varphi\varphi}\Omega_{\rm orb}
}{
\sqrt{\mathcal N_{\rm K}}
}
\right|_{\theta=\theta_{\rm d}(r)}.
\end{equation}
Equations~\eqref{Energy02} and
\eqref{AngularMomentum02} retain the full
radial and angular dependence of the conformal
factor and replace expanded expressions based
on an independently prescribed constant
Pontryagin invariant.

To identify the stable portions of the orbit
family, we also evaluate coupled radial--polar
perturbations. Introduce
\begin{equation}\label{eq:orbit-potential-stability}
U
=
1+\bar g^{tt}\widetilde E^2
-2\bar g^{t\varphi}\widetilde E\widetilde L
+\bar g^{\varphi\varphi}\widetilde L^2.
\end{equation}
At each circular orbit, define
\begin{equation}\label{eq:orbit-stability-matrix}
\begin{aligned}
H_{ij}
&=
\left.
\frac{\partial^2U}{\partial q^i\partial q^j}
\right|_{\widetilde E,\widetilde L},
\qquad
(q^1,q^2)=(r,\theta),
\\
G
&=
\operatorname{diag}
\left(\bar g_{rr},\bar g_{\theta\theta}\right),
\\
K
&=
\frac{1}{2(u^t)^2}
G^{-1/2}HG^{-1/2}.
\end{aligned}
\end{equation}
The derivatives defining $H$ hold
$\widetilde E$ and $\widetilde L$ fixed at
their values for the orbit being tested.
The eigenvalues of $K$ are the squared
coordinate-time frequencies of the two coupled
meridional modes. Both must be positive for
linear radial--polar stability.
The inner boundary used in the figures is
the first loss of stability encountered when
following the selected branch inward from
large radius. No assumption about disconnected
inner stable branches is required.

\begin{figure}[H]
\centering
\includegraphics[width=\linewidth]
{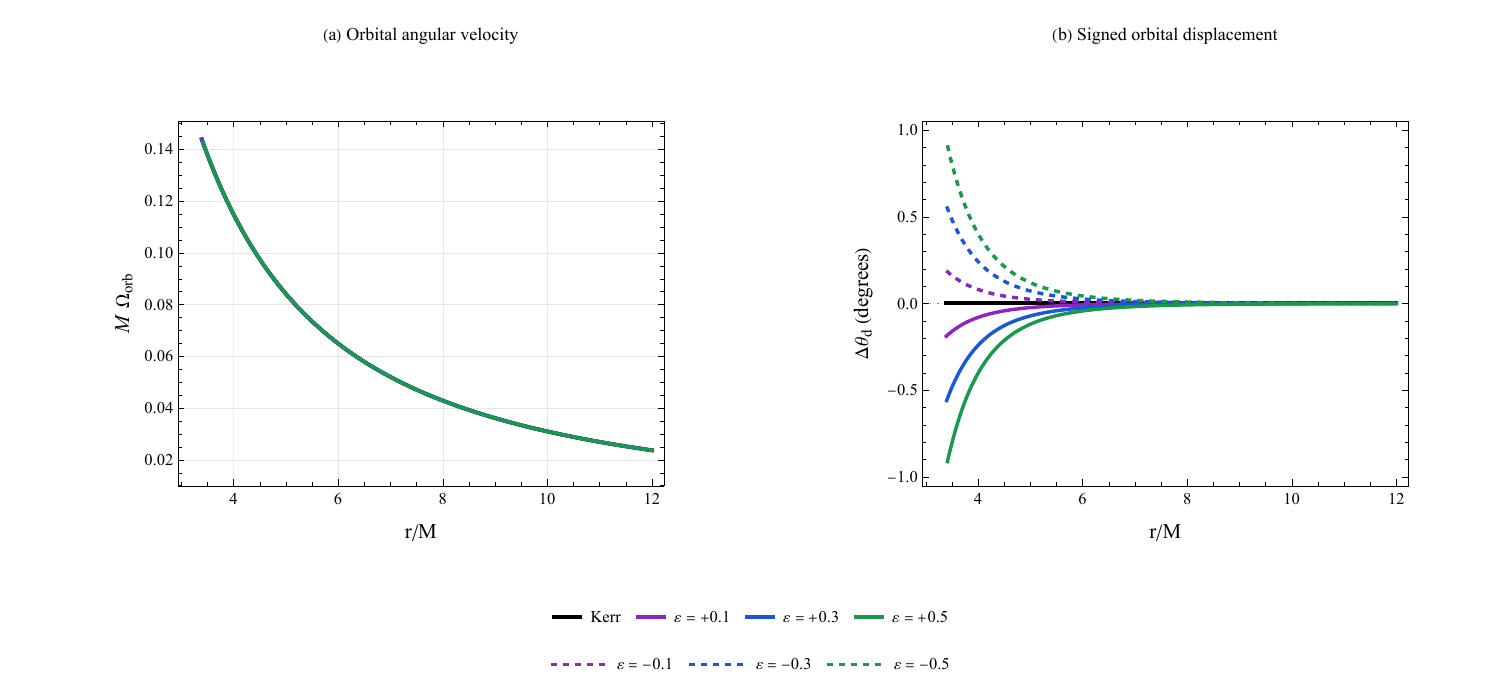}
\caption{
Circular timelike geodesics on the outer connected
stable prograde branch for $a/M=0.7$.
(a) Orbital angular velocity $M\Omega_{\rm orb}$
for $\varepsilon=0,0.1,0.3,0.5$; corresponding
negative-coupling branches have the same angular
velocity and are not drawn separately.
(b) Signed polar displacement
$\Delta\theta_{\rm d}=\theta_{\rm d}-\pi/2$,
displayed in degrees, for
$\varepsilon=0,\pm0.1,\pm0.3,\pm0.5$.
Matching colors identify equal $|\varepsilon|$;
solid colored curves represent positive couplings
and dashed curves represent negative couplings.
Opposite coupling signs produce reflected orbit
surfaces, while Kerr remains equatorial.
}
\label{PlotAngularVelocity01}
\end{figure}

Figure~\ref{PlotAngularVelocity01} shows the
orbital angular velocity and the signed
polar displacement of the circular-orbit
surface. For the adopted orientation,
positive couplings give
$\Delta\theta_{\rm d}<0$
$(\theta_{\rm d}<\pi/2)$, whereas negative
couplings give the reflected displacement
$\Delta\theta_{\rm d}>0$.
Kerr remains on the equatorial plane.
Corresponding branches with opposite
coupling signs have identical orbital
angular velocities and inner stability
radii. Over the sampled values, the
inner boundary moves outward as
$|\varepsilon|$ increases.
This change in the inner boundary
should be distinguished from the
change in orbital angular velocity
at a fixed radius.

\begin{figure}[H]
\centering
\includegraphics[width=0.95\linewidth]
{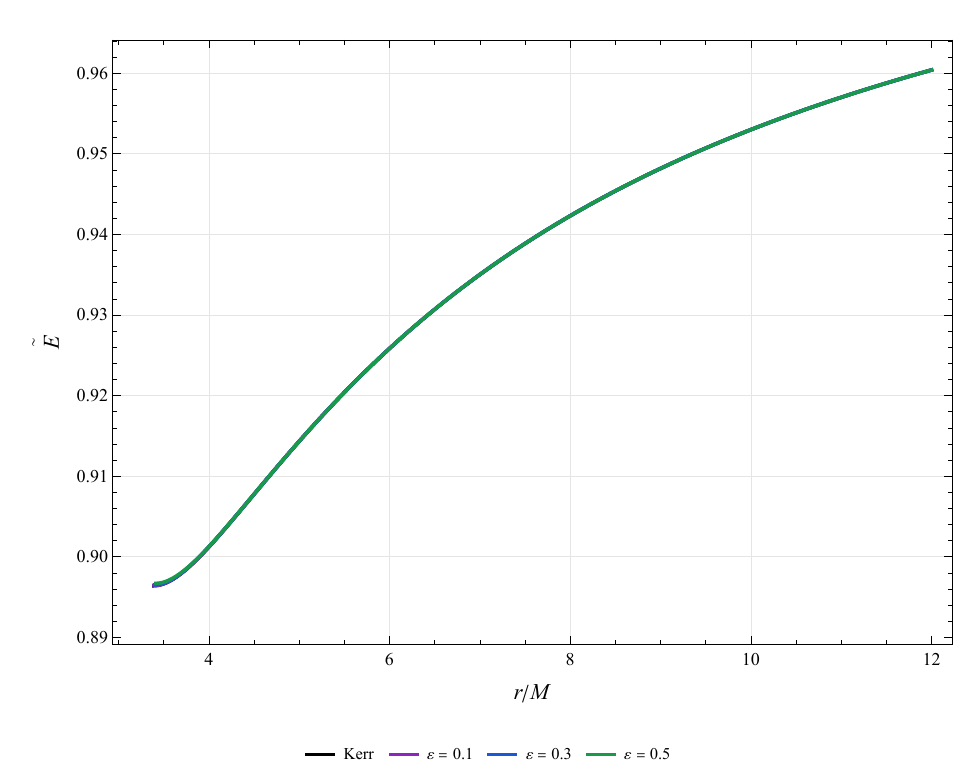}
\caption{
Specific energy $\widetilde E$ on the outer
connected stable prograde circular-orbit
branch for $a/M=0.7$ and
$\varepsilon=0,0.1,0.3,0.5$.
Each curve is evaluated on its own
$\theta_{\rm d}(r)$ and terminates at its
marginally stable inner boundary.
}
\label{PlotEnergy01}
\end{figure}

\begin{figure}[H]
\centering
\includegraphics[width=0.95\linewidth]
{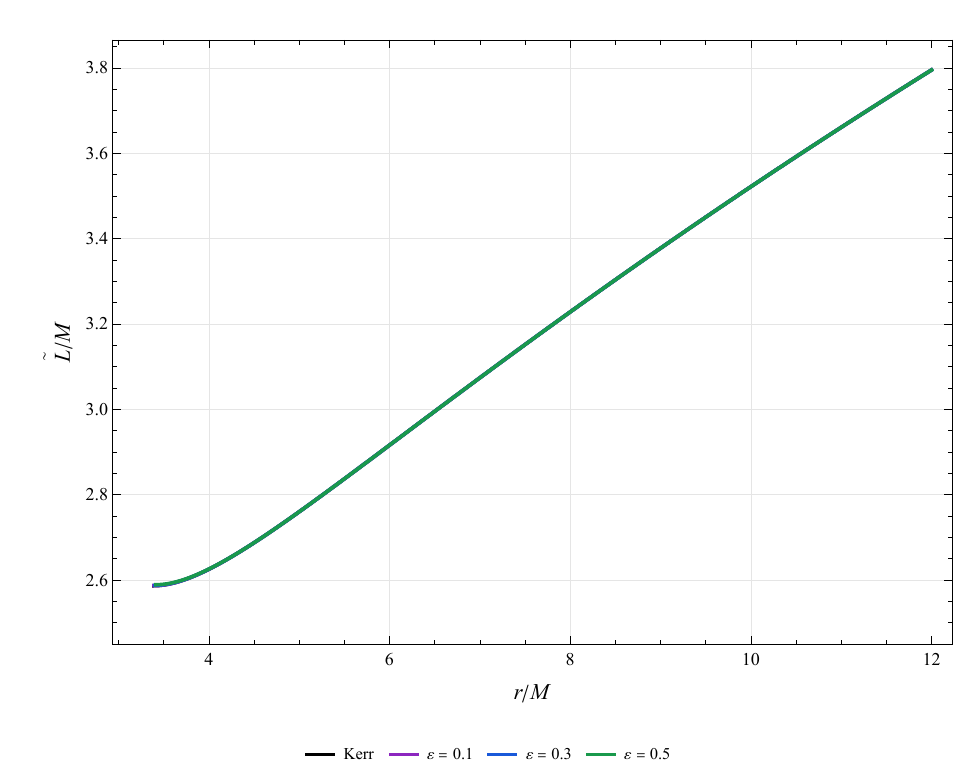}
\caption{
Specific axial angular momentum
$\widetilde L/M$ on the same stable
circular-orbit families as in
Fig.~\ref{PlotEnergy01}.
The full position-dependent Pontryagin
invariant is used in every calculation.
}
\label{PlotAngularMomentum01}
\end{figure}

Figures~\ref{PlotEnergy01} and
\ref{PlotAngularMomentum01} display the
corrected specific energy and angular
momentum. The differences from Kerr are
small for the illustrated spin and couplings.
For example, at $r/M=5$, increasing
$\varepsilon$ from $0$ to $0.5$ changes
$\widetilde E$ from approximately
$0.91429717$ to $0.91430002$ and
$\widetilde L/M$ from approximately
$2.75953958$ to $2.75957891$.
The corresponding angular velocity changes
from $M\Omega_{\rm orb}\simeq0.08417268$
to $0.08417385$.
Thus, these quantities are slightly larger
than their Kerr values at this radius;
a universal decrease with deformation is
not supported by this calculation.

For the same parameter sequence, the stable
inner radius changes from
$r_{\rm in}/M\simeq3.393129$ in Kerr to
$r_{\rm in}/M\simeq3.415523$ at
$\varepsilon=0.5$.
The latter orbit has
$\theta_{\rm in}\simeq89.0868^\circ$.
These comparisons refer to geodesic families
and do not independently determine the rate
of energy dissipation or the trajectory of
matter undergoing viscous accretion.

Finally, once the metric, radius, and
circular-geodesic branch are specified,
$\Omega_{\rm orb}$ is determined by the
equilibrium equations and is independent of
the test particle's rest mass.
The corresponding $\widetilde E$ and
$\widetilde L$ are then fixed by normalization.
This does not mean that arbitrary particles
at the same radius, with different velocities
or on different orbital branches, share
the same angular velocity.

\subsubsection{Reflection symmetry and the role of
the deformation}
\label{ss:reflection-role}

The parity-sensitive deformation affects the
geometry through the reflection properties of
the seed Pontryagin invariant:
\begin{equation}\label{eq:reflection-P-Omega}
\begin{aligned}
\mathcal P(r,\pi-\theta)
&=-\mathcal P(r,\theta),
\\
\Omega(r,\pi-\theta;\varepsilon)
&=\Omega(r,\theta;-\varepsilon).
\end{aligned}
\end{equation}
Thus, reversing the deformation coupling maps
the geometry to its equatorially reflected
counterpart. At a fixed nonzero coupling,
equatorial reflection is generally not a
symmetry of the metric.

For corresponding smooth circular-orbit
branches connected to Kerr, this mapping gives
\begin{equation}\label{eq:reflection-orbit}
\begin{aligned}
\theta_{\rm d}(r;-\varepsilon)
&=
\pi-\theta_{\rm d}(r;\varepsilon),
\\
\Delta\theta_{\rm d}(r;-\varepsilon)
&=
-\Delta\theta_{\rm d}(r;\varepsilon),
\end{aligned}
\end{equation}
where
$\Delta\theta_{\rm d}
=\theta_{\rm d}-\pi/2$.
Figure~\ref{PlotAngularVelocity01}(b)
displays this signed displacement.
For the adopted orientation and positive
spin, positive couplings place the selected
branch at $\theta_{\rm d}<\pi/2$, whereas
negative couplings place the corresponding
branch at $\theta_{\rm d}>\pi/2$.
The two branches are mirror images rather
than physically unrelated orbit families.

For example, at $a/M=0.7$ and $r/M=4$,
the couplings $\varepsilon=+0.5$ and
$-0.5$ give
$\theta_{\rm d}\simeq89.596301^\circ$
and $90.403699^\circ$, respectively.
The sign of the displacement therefore
identifies the direction of reflection
breaking relative to the fixed coordinate
orientation.

By contrast, the corresponding orbital
quantities obey
\begin{equation}\label{eq:reflection-even-orbits}
\begin{aligned}
\widetilde E(r;-\varepsilon)
&=\widetilde E(r;\varepsilon),
\\
\widetilde L(r;-\varepsilon)
&=\widetilde L(r;\varepsilon),
\\
\Omega_{\rm orb}(r;-\varepsilon)
&=\Omega_{\rm orb}(r;\varepsilon).
\end{aligned}
\end{equation}
The meridional stability eigenvalues and
the inner stability radius are also
unchanged between these corresponding
reflected branches.
Consequently, the negative-coupling
frequency curves coincide with their
positive-coupling counterparts in
Fig.~\ref{PlotAngularVelocity01}(a).

For a smooth expansion about Kerr,
the signed displacement is odd in
$\varepsilon$, whereas these orbital
quantities are even:
\[
\Delta\theta_{\rm d}=O(\varepsilon),
\qquad
\Delta\widetilde E,\,
\Delta\widetilde L,\,
\Delta\Omega_{\rm orb}
=O(\varepsilon^2).
\]
These relations apply to the corresponding
smooth branch; they need not describe
behavior across a branch bifurcation.

This distinction also clarifies the
thermal results presented below.
Under the same accretion rate, boundary
conditions, and symmetric emission
prescription, reflecting the orbital
surface leaves the induced measure and
the local radial thermal profiles unchanged:
\begin{equation}\label{eq:reflection-even-thermal}
\begin{aligned}
F(r;-\varepsilon)&=F(r;\varepsilon),
\\
T_{\rm eff}(r;-\varepsilon)
&=T_{\rm eff}(r;\varepsilon).
\end{aligned}
\end{equation}
The emitted Killing-energy profile is
likewise unchanged.
These thermal quantities characterize
the magnitude of the deformation within
the adopted model, but do not determine
the sign of the reflection breaking.
The signed orbital displacement provides
the more direct illustration of that
asymmetry. Neither statement by itself
establishes an observational detection
of parity violation.

\FloatBarrier
\endgroup
\section{Effective potential}\label{EffectivePotential}
\subsection{The Effective potential}\label{tEP01}

\begingroup

An effective potential provides a useful description
of the allowed motion and local stability of test
particles after eliminating the temporal and
azimuthal velocities using the conserved quantities.
For the stationary, axisymmetric geometry considered
here, this reduction generally leaves a
two-dimensional problem in $(r,\theta)$.
A one-dimensional radial description cannot be
assumed without establishing the conditions that
confine the trajectory to a specified surface.

Using
$u_t=-\widetilde E$,
$u_\varphi=\widetilde L$, and
$\bar g_{\mu\nu}u^\mu u^\nu=-1$, the normalization
condition becomes
\begin{equation}\label{RadialEquation}
\begin{aligned}
&
\bar g_{rr}\dot r^2
+\bar g_{\theta\theta}\dot\theta^2
+\bar g^{tt}\widetilde E^2
\\
&\quad
-2\bar g^{t\varphi}\widetilde E\widetilde L
+\bar g^{\varphi\varphi}\widetilde L^2
=-1.
\end{aligned}
\end{equation}
The inverse metric components multiply the
conserved covariant momenta, whereas the covariant
components $\bar g_{rr}$ and
$\bar g_{\theta\theta}$ multiply the contravariant
velocities $\dot r$ and $\dot\theta$.
This distinction is essential for a consistent
normalization equation.

We use the potential $U$ introduced in the
preceding subsection. Its relationship to the
effective-potential convention $V_{\rm eff}$ is
\begin{equation}\label{Veff01}
\begin{aligned}
U(r,\theta;\widetilde E,\widetilde L)
&=
1+\bar g^{tt}\widetilde E^2
-2\bar g^{t\varphi}\widetilde E\widetilde L
+\bar g^{\varphi\varphi}\widetilde L^2,
\\
V_{\rm eff}
&\equiv -U
\\
&=
-1+
\frac{
\widetilde E^2\bar g_{\varphi\varphi}
+2\widetilde E\widetilde L\bar g_{t\varphi}
+\widetilde L^2\bar g_{tt}
}{
\bar g_{t\varphi}^{\,2}
-\bar g_{tt}\bar g_{\varphi\varphi}
}.
\end{aligned}
\end{equation}
Consequently,
\[
\bar g_{rr}\dot r^2
+\bar g_{\theta\theta}\dot\theta^2
=-U=V_{\rm eff}.
\]
In the exterior region, the meridional kinetic
terms are nonnegative. Thus, a necessary
condition for allowed motion at the specified
$\widetilde E,\widetilde L$ is $U\leq0$,
or equivalently $V_{\rm eff}\geq0$.
The figures below display $U$ so that a stable
equilibrium has the usual local-minimum
interpretation.

For the conformal-Kerr metric in
Eq.~\eqref{PVM}, the inverse metric satisfies
$\bar g^{\mu\nu}=\Omega^{-1}g_{\rm Kerr}^{\mu\nu}$.
The potential can therefore be written compactly as
\begin{equation}\label{Veff02}
\begin{aligned}
U
=
1+\frac{1}{\Omega(r,\theta)\rho^2}
\Bigg[
&
-\frac{
\left[(r^2+a^2)\widetilde E
-a\widetilde L\right]^2
}{\Delta}
\\
&+
\left(
\frac{\widetilde L}{\sin\theta}
-a\widetilde E\sin\theta
\right)^2
\Bigg],
\qquad
V_{\rm eff}=-U.
\end{aligned}
\end{equation}
Here, $\Omega(r,\theta)$ contains the full
position-dependent seed Pontryagin invariant.
Equation~\eqref{Veff02} replaces the expanded
expression obtained by treating that invariant
as an independently prescribed constant.

A circular geodesic at $(r_0,\theta_0)$ satisfies
\begin{equation}\label{eq:potential-circular-conditions}
U(r_0,\theta_0)=0,
\qquad
\partial_rU(r_0,\theta_0)=0,
\qquad
\partial_\theta U(r_0,\theta_0)=0,
\end{equation}
where $\widetilde E$ and $\widetilde L$ are held
fixed at their values for that orbit.
In particular, replacing them by the functions
$\widetilde E(r)$ and $\widetilde L(r)$ of an
entire circular-orbit family before differentiating
would not give the required equilibrium or
stability derivatives.

Local radial--polar stability is determined by
the full fixed-$\widetilde E,\widetilde L$
Hessian of $U$, including its mixed derivative.
The kinetic metric factors and the conversion
to coordinate time are included in the matrix
$K$ defined in Eq.~\eqref{eq:orbit-stability-matrix}.
A positive-definite Hessian gives a local minimum
of $U$ and linear meridional stability.
Marginal stability requires a vanishing mode
frequency while the other mode remains
nonnegative. A radial extremum alone does not
identify the innermost stable circular orbit.

For Figure~\ref{PlotEffectivePotential01},
we choose a reference radius $r_0/M=4$ and
$a/M=0.7$. For each deformation coupling,
we solve both circular-orbit equilibrium
conditions to obtain
$\theta_0$, $\widetilde E_0$, and
$\widetilde L_0$.
The radial slices are then defined by
\[
U_{\rm slice}(r;\varepsilon)
=
U\left(
r,\theta_0(\varepsilon);
\widetilde E_0(\varepsilon),
\widetilde L_0(\varepsilon)
\right),
\]
with all three reference quantities held fixed
along each individual curve.
These curves compare the local potential
structure around corresponding circular
orbits; they do not compare trajectories with
identical conserved quantities across
different geometries.
Furthermore, fixing $\theta=\theta_0$ defines
a diagnostic slice, not an assertion that a
radially perturbed geodesic remains on that
constant-angle surface.

\begin{figure}[H]
\centering
\includegraphics[width=\linewidth]
{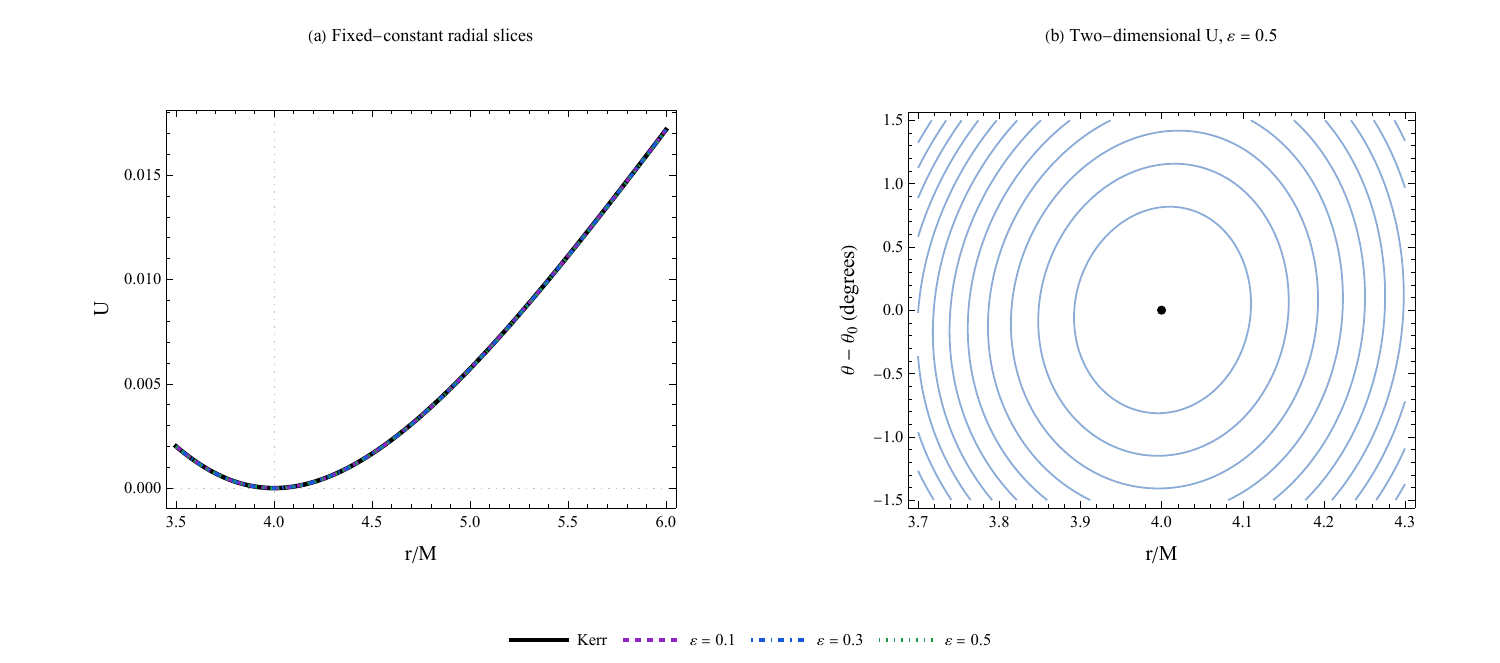}
\caption{
Effective-potential diagnostics for $a/M=0.7$
and reference circular orbits at $r_0/M=4$.
Left: radial slices of $U=-V_{\rm eff}$ for
$\varepsilon=0,0.1,0.3,0.5$.
For each curve, the reference angle and the
specific energy and angular momentum are
calculated from the corresponding circular
geodesic and are held fixed as $r$ varies.
Right: local contours of the full
two-dimensional potential for
$\varepsilon=0.5$, with
$\widetilde E_0\simeq0.901227019$ and
$\widetilde L_0/M\simeq2.625369638$.
The angular coordinate is displayed relative
to $\theta_0\simeq89.596301^\circ$.
The marked point is the reference circular
orbit. These are stable reference orbits,
not marginally stable orbits.
}
\label{PlotEffectivePotential01}
\end{figure}

The radial slices in
Fig.~\ref{PlotEffectivePotential01} have
stationary points at the reference radius
by construction. The two-dimensional
calculation confirms that the selected
reference orbits are locally stable.
For example, at $\varepsilon=0.5$,
the dimensionless squared coordinate-time
mode frequencies are approximately
$M^2\kappa_1^2=0.00141258$ and
$M^2\kappa_2^2=0.00981450$,
both positive.
Their proximity to the Kerr values explains
the small separation of the radial
potential curves.

These stationary points must not be
identified with the ISCO.
Determining the inner stability boundary
requires following the circular-orbit
family inward and monitoring the coupled
mode frequencies.
The potential plots alone also do not
establish a universal inward or outward
shift of all stable orbits with increasing
deformation.

\FloatBarrier
\endgroup
\subsection{Innermost stable circular orbits (ISCO)}
\label{SISCO}

\begingroup

The innermost stable circular orbit marks a
boundary of stability of circular timelike
geodesics. A circular orbit has constant
$r$ and $\theta$, but these conditions alone
do not establish either stability or
marginal stability.
For the conformal-Kerr geometry, radial and
polar perturbations generally couple.
Consequently, the stability boundary must
be determined from the full meridional
perturbation problem rather than from a
radial second derivative alone.

We follow the prograde circular-orbit
branch connected continuously to Kerr,
starting at large radius and proceeding
inward. Throughout this subsection,
$r_{\rm ISCO}\equiv r_{\rm in}$ denotes
the first loss of meridional stability
encountered along this outer connected
branch. The quantities
$\theta_{\rm ISCO}$,
$\widetilde E_{\rm ISCO}$, and
$\widetilde L_{\rm ISCO}$
are evaluated at this boundary.
This definition does not assert the
absence of disconnected stable orbital
bands at smaller radii, and it should
not be confused with the smallest radius
of every possible stable orbit in the
spacetime.

We use the potential
$U(r,\theta;\widetilde E,\widetilde L)$
defined in Eq.~\eqref{Veff01}, with
$V_{\rm eff}=-U$.
The circular-orbit conditions and the
marginal-stability condition are
\begin{equation}\label{ConditionISCO}
\begin{aligned}
U(r_{\rm ISCO},\theta_{\rm ISCO};
  \widetilde E_{\rm ISCO},
  \widetilde L_{\rm ISCO})
&=0,
\\
\left.\partial_r U\right|_{\rm ISCO}
&=0,
\\
\left.\partial_\theta U\right|_{\rm ISCO}
&=0,
\\
\lambda_{\min}(K_{\rm ISCO})&=0,
\\
\lambda_{\max}(K_{\rm ISCO})&>0.
\end{aligned}
\end{equation}
Here, $K$ is the coupled radial--polar
stability matrix defined in
Eq.~\eqref{eq:orbit-stability-matrix}.
The derivatives are taken with
$\widetilde E$ and $\widetilde L$ held
fixed and are subsequently evaluated at
$(r_{\rm ISCO},\theta_{\rm ISCO};
\widetilde E_{\rm ISCO},
\widetilde L_{\rm ISCO})$.

In particular, the Hessian entering $K$
contains the mixed derivative
$\partial_r\partial_\theta U$.
The factors involving
$\bar g_{rr}$ and $\bar g_{\theta\theta}$
account for the meridional kinetic terms,
while $(u^t)^{-2}$ converts the squared
proper-time mode frequencies to
coordinate-time frequencies.
Both eigenvalues are positive on the
linearly stable branch. At the boundary
considered here, the smaller eigenvalue
vanishes while the other remains positive.

Table~\ref{Table01} gives the numerical
results for $a/M=0.7$.
The deformation is specified by
$\varepsilon=\alpha/(M\Lambda)^4$.
The seed Pontryagin invariant
$\mathcal P(r,\theta;M,a)$ is evaluated
locally and is not scanned as an
independent constant.
The table also lists the orbital polar
angle, the specific energy at the ISCO,
and the binding-energy diagnostic
\[
\eta_{\rm bind}
\equiv 1-\widetilde E_{\rm ISCO}.
\]

\begin{table}[H]
\centering
\small
\setlength{\tabcolsep}{4pt}
\resizebox{\linewidth}{!}{%
\begin{tabular}{lcccccc}
\hline
Geometry
& $a/M$
& $\varepsilon$
& $r_{\rm ISCO}/M$
& $\theta_{\rm ISCO}\,[^\circ]$
& $\widetilde E_{\rm ISCO}$
& $\eta_{\rm bind}$
\\
\hline
Kerr
& 0.7 & 0
& 3.393128
& 90.000000
& 0.896395272
& 0.103604728
\\
Conformal Kerr
& 0.7 & 0.1
& 3.394071
& 89.811069
& 0.896407360
& 0.103592640
\\
Conformal Kerr
& 0.7 & 0.3
& 3.401463
& 89.439790
& 0.896502591
& 0.103497409
\\
Conformal Kerr
& 0.7 & 0.5
& 3.415523
& 89.086784
& 0.896685710
& 0.103314290
\\
\hline
\end{tabular}%
}
\caption{
ISCO properties of the outer connected prograde
circular-orbit branch for $a/M=0.7$.
Here, $r_{\rm ISCO}\equiv r_{\rm in}$ denotes
the first loss of radial--polar stability
encountered when following this branch inward
from large radius.
The radial and polar equilibrium equations
are solved simultaneously, and marginal
stability is determined from the coupled
meridional modes.
The quantities $\theta_{\rm ISCO}$ and
$\widetilde E_{\rm ISCO}$ are the orbital
polar angle and specific energy at this boundary.
The binding-energy diagnostic is
$\eta_{\rm bind}=1-\widetilde E_{\rm ISCO}$;
it does not by itself determine the radiative
efficiency measured by a distant observer.
}
\label{Table01}
\end{table}

The Kerr limit recovers the standard
prograde result
$r_{\rm ISCO}/M\simeq3.393128470$
for $a/M=0.7$.
The ISCO radii were checked under
refinement of the stability derivatives;
the values quoted to six decimal places
were unchanged.

For the sampled couplings, the ISCO
boundary moves outward and the orbit
departs from the equatorial plane.
At $\varepsilon=0.5$, the radius is about
$0.660\%$ larger than in Kerr and the
orbital angle differs from $\pi/2$ by
approximately $0.9132^\circ$.
The corresponding increase in
$\widetilde E_{\rm ISCO}$ produces a small
decrease in $\eta_{\rm bind}$.
These trends describe the specified
spin, parameter range, and orbital branch;
they do not establish a universal
monotonic behavior for all deformations.

The location and stability of circular
orbits are important inputs to accretion
models. In the standard zero-torque,
geometrically thin disk approximation,
the ISCO is commonly used to prescribe
the inner boundary of the radiating disk.
For the present geometry, adopting
$r_{\rm ISCO}$ as that boundary additionally
requires a consistent disk model on the
off-equatorial orbital surface.
The physical disk edge, stress distribution,
and transition to plunging motion are not
determined by the geodesic calculation
alone.

Similarly, the radiation-flux integral
depends on the inner boundary as well as
on the orbital quantities and the
appropriate disk-surface measure.
Consequently, Table~\ref{Table01} supplies
geodesic inputs for the subsequent
radiative calculation, rather than an
independent prediction of a measured
accretion spectrum.

\FloatBarrier
\endgroup
\subsection{Radiative efficiency}\label{Seta}

\begingroup

In a radiatively efficient thin accretion disk,
matter gradually moves inward through a sequence
of approximately circular orbits while angular
momentum is transported by internal stresses.
The associated decrease in orbital energy
provides an energy budget for radiation.
In the standard zero-torque approximation,
the radiating disk terminates near the ISCO,
and the subsequent plunging flow is assumed
to contribute negligibly to the disk luminosity.
These assumptions must be distinguished from
the geodesic calculation that determines
the ISCO itself.

The conserved specific energy
$\widetilde E$ is defined with respect to
the stationary Killing vector normalized
at spatial infinity.
For matter supplied with negligible binding
and kinetic energy at infinity,
$\widetilde E_\infty=1$.
The specific orbital energy available between
infinity and the adopted inner boundary is
therefore
$\widetilde E_\infty-\widetilde E_{\rm ISCO}$.
We characterize this energy difference by
the binding-energy diagnostic
\begin{equation}\label{eta01}
\eta_{\rm bind}
\equiv
\widetilde E_\infty-\widetilde E_{\rm ISCO}
=
1-\widetilde E_{\rm ISCO},
\qquad
\widetilde E_\infty=1.
\end{equation}
Here, the energy difference is expressed
per unit supplied rest-mass energy.
The expression $1-\widetilde E_\infty$
does not describe the energy released
between infinity and the ISCO; it would
vanish for the assumed supply conditions.

Under the standard thin-disk energy-balance
assumptions, $\eta_{\rm bind}$ can approximate
the radiative efficiency.
This identification requires negligible
torque at the adopted inner boundary,
negligible inward advection of dissipated
heat, and no significant loss of the
available energy to winds, mechanical
outflows, or other nonradiative channels.
It also assumes that stresses and additional
radiation in the plunging region can be
neglected. For the conformal-Kerr geometry,
the disk conservation equations must
additionally be justified on the
off-equatorial orbital surface before
this identification is applied to a
self-consistent accretion solution.

The efficiency associated with radiation
that actually escapes to infinity is
defined separately as
\begin{equation}\label{eq:escaping-radiative-efficiency}
\eta_{\rm rad,\infty}
\equiv
\frac{L_{\rm esc,\infty}}{\dot M c^2},
\end{equation}
where $\dot M$ is the supplied rest-mass
accretion rate and $L_{\rm esc,\infty}$
is the total escaping radiative power
measured at infinity. The factor $c^2$
is displayed explicitly to clarify the
normalization; $c=1$ in the geometrized
units used elsewhere.
Evaluating this luminosity requires a
radiation model and photon propagation,
including energy shifts and photon capture.
Returning radiation can also alter the
disk energy balance and redistribution
of the emitted power.
Consequently, $\eta_{\rm rad,\infty}$
cannot be inferred from
$\widetilde E_{\rm ISCO}$ alone.
An observer-dependent flux further
depends on viewing inclination and
radiative transfer.

Table~\ref{Table01} reports
$\eta_{\rm bind}$ rather than a
calculated escaping radiative efficiency.
For $a/M=0.7$, the values are
\[
\begin{aligned}
\varepsilon=0:
&\qquad \eta_{\rm bind}=0.103604728,
\\
\varepsilon=0.1:
&\qquad \eta_{\rm bind}=0.103592640,
\\
\varepsilon=0.3:
&\qquad \eta_{\rm bind}=0.103497409,
\\
\varepsilon=0.5:
&\qquad \eta_{\rm bind}=0.103314290.
\end{aligned}
\]
Thus, over the sampled positive couplings,
the increase in
$\widetilde E_{\rm ISCO}$ produces a small
decrease in the available binding energy.
Between Kerr and $\varepsilon=0.5$,
the diagnostic decreases from approximately
$10.3605\%$ to $10.3314\%$ of the supplied
rest-mass energy. This corresponds to a
relative decrease of approximately
$0.2803\%$, or $0.0290$ percentage points.
It does not independently establish the
same fractional change in the luminosity
received by a distant observer.

The deformation dependence in these results
is controlled by $\varepsilon$ at fixed
$a/M$, with the Pontryagin invariant
$\mathcal P(r,\theta;M,a)$ evaluated locally.
The invariant is not an independent
parameter that can be increased separately.
The trend in Table~\ref{Table01} applies
to the specified spin, couplings, and
outer connected circular-orbit branch;
it should not be generalized to all
parameter values without further calculation.

Finally, geometrically thick disks,
inefficient cooling, substantial magnetic
stresses, and departures from steady
accretion can invalidate the assumptions
underlying the standard thin-disk estimate.
Local thermodynamic equilibrium and an
optically thick emission prescription,
when adopted, concern the thermal
radiation model and do not by themselves
guarantee that
$\eta_{\rm rad,\infty}=\eta_{\rm bind}$.
The binding-energy values reported here
therefore provide a geodesic benchmark
for the subsequent disk calculation,
rather than a complete prediction of
the observed radiative efficiency.

\endgroup

\section{Radiative properties in the Novikov--Thorne
approximation for parity-violating gravity}
\label{SRPPVgravity}

\begingroup

\subsection{Radiation flux}\label{sSFR}

We construct a stationary, axisymmetric,
radiatively efficient thin-disk model on the
outer connected stable circular-orbit surface
$\theta=\theta_{\rm d}(r)$ obtained in the
preceding sections.
The disk has a small proper thickness compared
with its local radial and curvature scales.
Its self-gravity and backreaction on the
background metric are neglected.
The inward rest-mass accretion rate
$\dot M>0$ is constant, with no mass loss
to a wind.

At leading order, the azimuthal motion follows
the circular geodesics of this surface.
A small meridional drift satisfies
$u^\theta=\theta_{\rm d}'u^r$.
The departures from circular geodesic motion,
pressure support, and advective heat transport
are neglected at this order.
We assume that dissipated heat is radiated
locally and that the integrated internal
torque vanishes at $r_{\rm ISCO}$.
External torques, mechanical outflows,
irradiation, photon capture, and returning
radiation are not included in the thermal
balance calculation below.

These assumptions specify a thin-disk
approximation rather than a complete
matter-coupled hydrodynamic solution.
In particular, the existence of the circular
geodesic surface alone does not establish
the disk thickness, optical depth, or
viscous inflow solution.

The disk worldvolume is parametrized by
$(t,r,\varphi)$, with embedding
$\theta=\theta_{\rm d}(r)$.
Because the Boyer--Lindquist metric has
no mixed radial--polar or meridional--azimuthal
components, its induced radial component is
\begin{equation}\label{eq:disk-induced-radial}
h_{rr}
=
\bar g_{rr}
+
\bar g_{\theta\theta}
\left(\frac{d\theta_{\rm d}}{dr}\right)^2.
\end{equation}
The induced components in the stationary
and azimuthal directions are
$h_{tt}=\bar g_{tt}$,
$h_{t\varphi}=\bar g_{t\varphi}$, and
$h_{\varphi\varphi}=\bar g_{\varphi\varphi}$,
evaluated on the surface.
The appropriate worldvolume measure is
\begin{equation}\label{eq:disk-worldvolume-measure}
\mathcal S(r)
\equiv
\sqrt{-\det h_{ab}}
=
\sqrt{
\left(
\bar g_{t\varphi}^{\,2}
-\bar g_{tt}\bar g_{\varphi\varphi}
\right)h_{rr}
}.
\end{equation}
Thus, $\mathcal S$ is not the square root
of the four-dimensional metric determinant.
In the equatorial Kerr limit,
$\mathcal S=r$.

Let $F(r)$ denote the emitted bolometric
energy flux from one disk face, measured
per unit proper area and proper time in
the approximately comoving frame.
Let $\mathcal G(r)$ denote the outward
integrated internal torque.
Assuming that the net emitted radiation
has no mean azimuthal momentum in that
frame, the vertically integrated angular
momentum and Killing-energy balances are
\begin{equation}\label{eq:disk-conservation}
\begin{aligned}
\frac{d}{dr}
\left(
\dot M\widetilde L-\mathcal G
\right)
&=
4\pi\mathcal S F\widetilde L,
\\
\frac{d}{dr}
\left(
\dot M\widetilde E
-\Omega_{\rm orb}\mathcal G
\right)
&=
4\pi\mathcal S F\widetilde E.
\end{aligned}
\end{equation}
The factor $4\pi$ includes integration over
azimuth and emission from both disk faces.
The use of $\mathcal S$ follows from
the proper worldvolume element.
Normals to the stationary, axisymmetric
surface have vanishing covariant $t$
and $\varphi$ components, so that the
normal part of the emitted momentum does
not contribute to these Killing charges.

Along a smooth family of circular geodesics,
the radial and polar equilibrium conditions
imply
\begin{equation}\label{eq:disk-geodesic-identity}
\frac{d\widetilde E}{dr}
=
\Omega_{\rm orb}
\frac{d\widetilde L}{dr}.
\end{equation}
Here and below, derivatives are total
derivatives along $\theta_{\rm d}(r)$.
Define
\[
\mathcal B(r)
\equiv
\widetilde E-\Omega_{\rm orb}\widetilde L
=\frac{1}{u^t}>0.
\]

To make the reduction explicit, subtract
$\Omega_{\rm orb}$ times the angular-momentum
balance from the energy balance. Since
$\dot M$ is constant and
$\widetilde E'=\Omega_{\rm orb}\widetilde L'$,
this gives
\begin{equation}
\label{eq:thermal-balance-subtraction}
-\Omega_{\rm orb}'\mathcal G
=
4\pi\mathcal S F B.
\end{equation}
Differentiating the definition of $B$ along
the circular-orbit surface yields
\begin{equation}
\label{eq:thermal-B-derivative}
B'
=
-\Omega_{\rm orb}'\widetilde L.
\end{equation}
Substitution into the angular-momentum
balance therefore gives
\begin{equation}
\label{eq:thermal-torque-integrating-factor}
\begin{aligned}
(B\mathcal G)'
&=
B'\mathcal G+B\mathcal G'
\\
&=
-\Omega_{\rm orb}'\widetilde L\mathcal G
+B\left(
\dot M\widetilde L'
-4\pi\mathcal S F\widetilde L
\right)
\\
&=
\dot M B\widetilde L'.
\end{aligned}
\end{equation}
Integrating from $r_{\rm ISCO}$ and imposing
$\mathcal G(r_{\rm ISCO})=0$ determines the
torque. Substitution into
Eq.~\eqref{eq:thermal-balance-subtraction}
then determines the local flux.

Combining Eq.~\eqref{eq:disk-conservation}
with Eq.~\eqref{eq:disk-geodesic-identity}
and imposing
$\mathcal G(r_{\rm ISCO})=0$
gives
\begin{equation}\label{RadiationFlux01}
\begin{aligned}
F(r)
=
-\frac{
\dot M\,\Omega_{\rm orb}'(r)
}{
4\pi\mathcal S(r)\mathcal B^2(r)
}
\int_{r_{\rm ISCO}}^r
\mathcal B(\hat r)
\widetilde L'(\hat r)\,d\hat r.
\end{aligned}
\end{equation}
The corresponding torque is
\begin{equation}\label{eq:disk-integrated-torque}
\mathcal G(r)
=
\frac{\dot M}{\mathcal B(r)}
\int_{r_{\rm ISCO}}^r
\mathcal B(\hat r)
\widetilde L'(\hat r)\,d\hat r.
\end{equation}
This derivation specifies the assumptions
under which the familiar flux structure
extends to the curved orbital surface.

The thin-flow approximation also requires
that motion along the surface remain
approximately circular.
Writing the small proper meridional
four-velocity component as
$\sqrt{h_{rr}}\,u^r=-v$,
the normalized temporal component differs
from its circular value by the factor
$\sqrt{1+v^2}$.
The additional normal acceleration
associated with following the curved
surface is quadratic in $v$ for a smooth
surface.
It can therefore be neglected at leading
order in sufficiently slow inflow.
This ordering does not resolve the
near-ISCO transition to plunging flow,
where a separate boundary-layer treatment
may be necessary.

For numerical comparisons, define
\begin{equation}\label{eq:disk-flux-normalization}
x=\frac{r}{M},
\qquad
\widehat F(x)
\equiv
\frac{M^2 F(r)}{\dot M}.
\end{equation}
The geometric mass parameter is used in
this definition.
In cgs units the same normalization reads
\[
F_{\rm cgs}
=
\frac{\dot M_{\rm cgs}c^6}
{G^2M_{\rm phys}^2}\,\widehat F.
\]

\begin{figure}[H]
\centering
\includegraphics[width=\linewidth]
{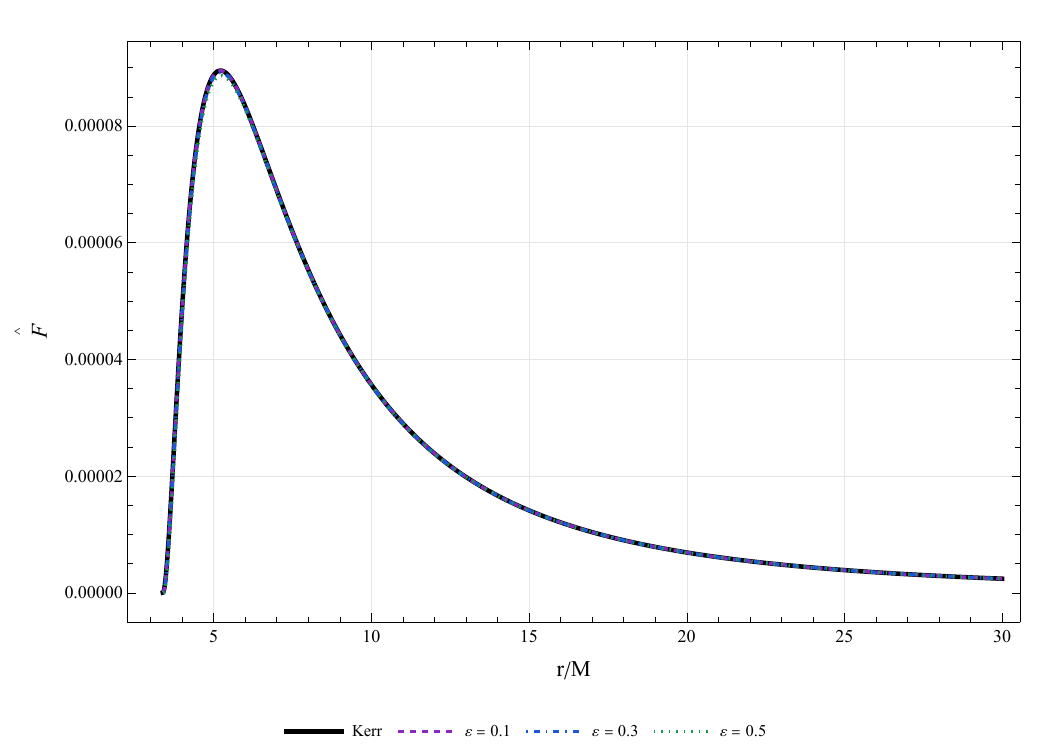}
\caption{
Normalized one-face thermal flux
$\widehat F$ for $a/M=0.7$ and
$\varepsilon=0,0.1,0.3,0.5$.
Each curve uses its own off-equatorial
circular-orbit surface, coupled-stability
inner boundary, and induced measure
$\mathcal S$.
The zero-torque condition gives
$F(r_{\rm ISCO})=0$.
The profiles describe locally emitted
flux within the stated thin-disk
approximation, not a received spectrum.
}
\label{PlotRadiationFlux01}
\end{figure}

Figure~\ref{PlotRadiationFlux01} shows
nonnegative flux profiles that vanish
at the adopted inner boundary, rise to
a maximum, and decrease at larger radius.
For the sampled couplings, the flux peak
moves slightly outward and decreases.
Between Kerr and $\varepsilon=0.5$,
its position changes from approximately
$r/M=5.22210$ to $5.24495$, while its
height decreases from
$8.94848\times10^{-5}$ to
$8.86172\times10^{-5}$, a reduction of
approximately $0.970\%$.

The change in the peak reflects the
combined variation of the inner boundary,
orbital quantities, their derivatives,
and the surface measure.
It cannot be attributed to the ISCO
shift alone.
The flux calculation does not determine
the disk density or establish a mechanism
for producing relativistic jets.

The numerical implementation recovers
the equatorial Kerr limit, verifies the
circular-geodesic identity, and checks
flux positivity and the zero-torque
boundary condition.
Doubling the radial integration grid
changed the flux by less than
$3.1\times10^{-9}$ of its maximum over
the tested interval, with the orbital
and inner-boundary calculations held fixed.
This check concerns integration-grid
convergence, rather than the validity
of the fluid approximation.

\subsection{Accretion disk temperature in the
Novikov--Thorne approximation}
\label{sSTemperature}

For an optically thick disk whose emergent
bolometric radiation can be represented
by a thermal effective temperature,
the one-face flux satisfies
\begin{equation}\label{Temperature01}
F(r)
=
\sigma_{\rm SB}T_{\rm eff}^4(r),
\qquad
T_{\rm eff}(r)
=
\left[
\frac{F(r)}{\sigma_{\rm SB}}
\right]^{1/4}.
\end{equation}
Here,
$\sigma_{\rm SB}
=5.670374419\times10^{-5}
\,{\rm erg\,cm^{-2}\,s^{-1}\,K^{-4}}$.
The quantity $T_{\rm eff}$ is a local
bolometric effective temperature.
Its definition does not establish that
the emerging spectrum is exactly Planckian.

When a disk-atmosphere model is used,
a color temperature may be introduced as
$T_{\rm col}=f_{\rm col}T_{\rm eff}$.
A diluted-blackbody prescription then
requires the corresponding intensity
normalization to preserve the bolometric
flux.
No color-correction factor is applied
in the present figures.
Atmospheric scattering and opacity can
modify the spectrum even in general
relativity; such modifications should
not automatically be attributed to
parity violation.

For the temperature plot we adopt the
illustrative physical normalization
\[
M_{\rm phys}=10M_\odot,
\qquad
\dot M_{\rm cgs}=10^{18}\,
{\rm g\,s^{-1}}.
\]
These choices set the dimensional scale;
they are not a fit to a particular source.
The assumptions of small disk thickness
and sufficient optical depth remain
requirements of the adopted model and
are not independently established by
the temperature calculation.

\begin{figure}[H]
\centering
\includegraphics[width=\linewidth]
{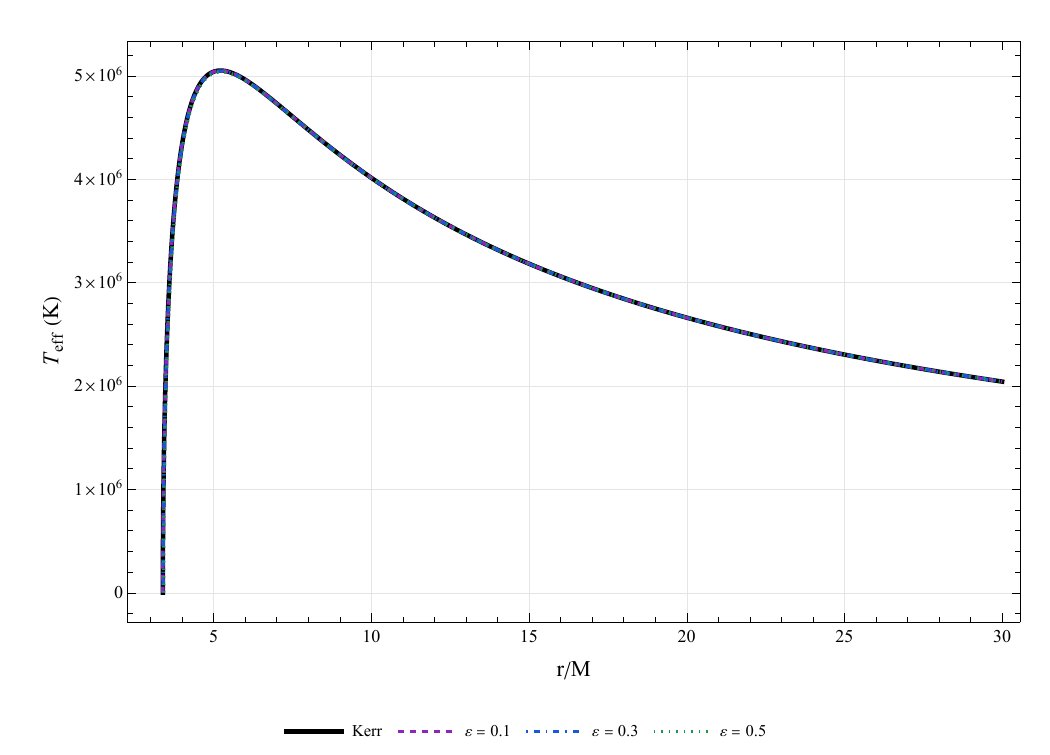}
\caption{
Local effective temperature for the
same disk models as in
Fig.~\ref{PlotRadiationFlux01}, with
$M_{\rm phys}=10M_\odot$ and
$\dot M_{\rm cgs}=10^{18}\,{\rm g\,s^{-1}}$.
The temperature is obtained from the
corrected one-face flux through
$T_{\rm eff}=(F/\sigma_{\rm SB})^{1/4}$.
No atmosphere color correction or
observer-dependent photon transfer is
included.
}
\label{PlotTemperature01}
\end{figure}

Figure~\ref{PlotTemperature01} shows that
the effective temperature vanishes at
the zero-torque inner boundary, rises
to a maximum, and decreases farther out.
It therefore does not decrease
monotonically across the entire disk.
Because $T_{\rm eff}\propto F^{1/4}$,
the temperature maximum occurs at the
same radius as the flux maximum.

For Kerr, the peak temperature is
approximately $5.05014\times10^6\,{\rm K}$;
for $\varepsilon=0.5$, it is
$5.03785\times10^6\,{\rm K}$.
The peak decreases by approximately
$0.243\%$ over this parameter interval.
This modest change is consistent with
the fourth-root dependence on flux.

For identical physical mass and accretion-rate
normalizations, the peak temperatures satisfy
\begin{equation}
\label{eq:thermal-peak-temperature-check}
\frac{T_{{\rm eff},\max}(\varepsilon)}
     {T_{{\rm eff},\max}(0)}
=
\left[
\frac{F_{\max}(\varepsilon)}
     {F_{\max}(0)}
\right]^{1/4}.
\end{equation}
This follows because the fourth-root map is
monotonic for nonnegative flux. It provides
an algebraic consistency check on the
temperature conversion, rather than an
independent validation of the flux model.

\subsection{Differential luminosity}
\label{sSDLumonosity}

To characterize the radial distribution
of emitted power, we define
$\mathcal L_{\rm em}^{K}$ as the
Killing-energy emission rate, integrated
over both disk faces and azimuth.
The superscript $K$ identifies the
energy associated with the stationary
Killing vector.
For emission with no mean comoving
azimuthal momentum, the differential
profile is
\begin{equation}\label{DLuminosity01}
\frac{d\mathcal L_{\rm em}^{K}}{d\ln r}
=
4\pi r\,\mathcal S(r)\,
\widetilde E(r)F(r).
\end{equation}
This expression includes the two-face
factor, the worldvolume measure, and
the conversion from emitted comoving
energy to Killing energy.
It is not an observer-dependent spectral
luminosity and does not exclude photons
that will subsequently be captured.

We normalize the profile by the supplied
rest-mass energy rate:
\[
\widehat{\mathcal L}(r)
\equiv
\frac{1}{\dot M c^2}
\frac{d\mathcal L_{\rm em}^{K}}{d\ln r},
\]
where $c=1$ in geometrized units.
With
$\widehat{\mathcal S}=\mathcal S/M$,
this becomes
\[
\widehat{\mathcal L}(x)
=
4\pi x\widehat{\mathcal S}(x)
\widetilde E(x)\widehat F(x).
\]

\begin{figure}[H]
\centering
\includegraphics[width=\linewidth]
{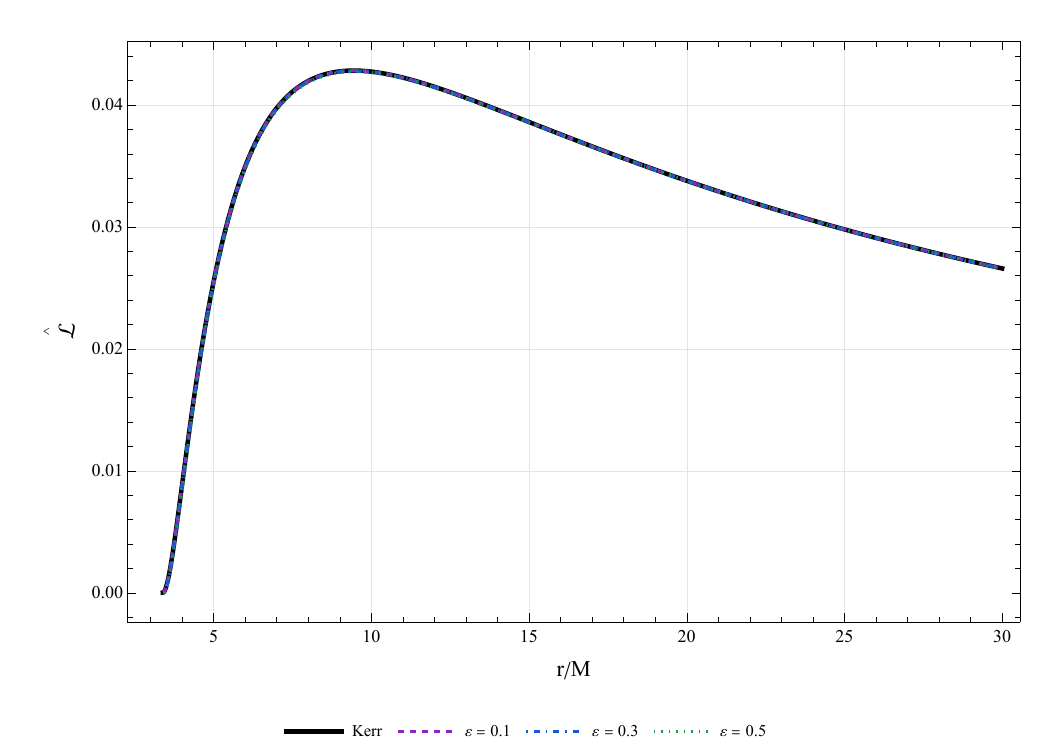}
\caption{
Normalized emitted Killing-energy
distribution
$\widehat{\mathcal L}
=(\dot M c^2)^{-1}
d\mathcal L_{\rm em}^{K}/d\ln r$
for the same parameters as in
Fig.~\ref{PlotRadiationFlux01}.
The quantity includes emission from both
disk faces but does not apply photon
capture, returning-radiation corrections,
or an observer-dependent transfer function.
}
\label{PlotDLuminosity01}
\end{figure}

Figure~\ref{PlotDLuminosity01} shows a
broad maximum in the emitted
Killing-energy distribution.
For Kerr, the maximum is approximately
$0.0428168$ at $r/M=9.44216$.
For $\varepsilon=0.5$, it is
$0.0427282$ at $r/M=9.46922$.
Thus, the peak moves slightly outward
and decreases by approximately $0.207\%$.
This does not establish the same
fractional change in a measured
spectral or bolometric flux.

The integrated profile satisfies the
finite-radius energy balance
\begin{equation}\label{eq:disk-global-energy-check}
\begin{aligned}
\frac{1}{\dot M}
\int_{r_{\rm ISCO}}^{R}
4\pi\mathcal S\widetilde E F\,dr
={}&
\widetilde E(R)
-\widetilde E_{\rm ISCO}
\\
&-
\Omega_{\rm orb}(R)
\frac{\mathcal G(R)}{\dot M},
\end{aligned}
\end{equation}
in geometrized units.
As $R\rightarrow\infty$, the last term
vanishes and $\widetilde E(R)\rightarrow1$,
giving the total emitted Killing-energy
budget $1-\widetilde E_{\rm ISCO}$.
At a finite outer radius, the remaining
outer-disk contribution must not be
mistaken for an energy-conservation error.

For the numerical calculation extending
to $R/M=1000$, the discrepancy between
the two sides of
Eq.~\eqref{eq:disk-global-energy-check}
was below $6.4\times10^{-12}$ in units
of the supplied rest-mass energy rate.
This validates the numerical energy
accounting within the stated closure.
A luminosity escaping to infinity or
received at a specified inclination
requires a separate radiation-transfer
calculation.

\paragraph{Scope of the numerical validation.}

The checks reported above test different
parts of the calculation. Kerr recovery
tests the zero-deformation limit;
circular-orbit equilibrium and
$\widetilde E'=\Omega_{\rm orb}\widetilde L'$
test the orbital inputs; and flux positivity,
the zero-torque boundary condition, and
the finite-radius energy identity test
the thermal construction.
The temperature relation in
Eq.~\eqref{eq:thermal-peak-temperature-check}
checks the conversion from flux to
effective temperature.

The quoted thermal-grid refinement holds
the orbital solution and inner boundary
fixed. It therefore measures convergence
of the thermal integration and does not
replace separate convergence checks of
the circular-orbit solver, stability
derivatives, and inner-boundary location.
Numerical convergence within this
approximation does not determine the
size of neglected physical corrections.

\FloatBarrier
\endgroup

\section{Von Zeipel surfaces}\label{SVZS}

\begingroup

Von Zeipel surfaces and relativistic radii
of gyration provide useful descriptions
of rotational motion in strong gravitational
fields \cite{29,30}.
However, geometric radius contours,
surfaces of constant fluid angular velocity,
and fluid equipotential surfaces must be
distinguished. They are not interchangeable
without additional assumptions about the
flow.

We first consider the geometric radius
associated with zero-angular-momentum
observers. Let
$\xi^\mu=(\partial_t)^\mu$ and
$\psi^\mu=(\partial_\varphi)^\mu$
denote the stationary and axial Killing
vectors. The ZAMO four-velocity is
\[
n^\mu
=
\frac{1}{N}
\left(
\xi^\mu+\omega\psi^\mu
\right),
\qquad
\omega
=
-\frac{\bar g_{t\varphi}}
{\bar g_{\varphi\varphi}},
\]
where the lapse is
\[
N^2
=
-\bar g_{tt}
+\frac{\bar g_{t\varphi}^{\,2}}
{\bar g_{\varphi\varphi}}
=
\frac{
\bar g_{t\varphi}^{\,2}
-\bar g_{tt}\bar g_{\varphi\varphi}
}{
\bar g_{\varphi\varphi}
}.
\]
The circumferential radius is
$\sqrt{\bar g_{\varphi\varphi}}$.
The corresponding ZAMO-based radius of
gyration is defined by
\begin{equation}\label{VZRadius01}
\begin{aligned}
\widetilde r
&\equiv
\frac{\sqrt{\bar g_{\varphi\varphi}}}{N}
\\
&=
\frac{
\bar g_{\varphi\varphi}
}{
\sqrt{
\bar g_{t\varphi}^{\,2}
-\bar g_{tt}\bar g_{\varphi\varphi}
}
}.
\end{aligned}
\end{equation}
The positive square root is chosen.
Thus, $\widetilde r$ is nonnegative
and has dimensions of length.
For a circular observer with angular
velocity $\Omega_{\rm orb}$, its azimuthal
velocity measured by a ZAMO is
\[
v^{\hat\varphi}
=
\widetilde r
\left(
\Omega_{\rm orb}-\omega
\right).
\]
This relation specifies the geometric
meaning of the radius used here.
The expression involving unspecified
components $\zeta_\mu$ is unnecessary
and is not used in the definition.

For the conformal transformation
$\bar g_{\mu\nu}=\Omega g^{\rm Kerr}_{\mu\nu}$,
the metric ratio in
Eq.~\eqref{VZRadius01} satisfies
\begin{equation}\label{eq:VZ-conformal-cancellation}
\begin{aligned}
\widetilde r
&=
\frac{
\Omega g^{\rm Kerr}_{\varphi\varphi}
}{
\sqrt{
\Omega^2
\left[
(g^{\rm Kerr}_{t\varphi})^2
-g^{\rm Kerr}_{tt}
g^{\rm Kerr}_{\varphi\varphi}
\right]
}
}
\\
&=
\frac{
g^{\rm Kerr}_{\varphi\varphi}
}{
\sqrt{
(g^{\rm Kerr}_{t\varphi})^2
-g^{\rm Kerr}_{tt}
g^{\rm Kerr}_{\varphi\varphi}
}
},
\end{aligned}
\end{equation}
because $\Omega>0$.
Therefore, the radius and its level
surfaces are identical to Kerr at fixed
Boyer--Lindquist coordinates and fixed
$M,a$, independently of the deformation
coupling.

Introducing
\[
\mathcal A(r,\theta)
\equiv
(r^2+a^2)^2-a^2\Delta\sin^2\theta,
\]
and using
$\bar g_{t\varphi}^{\,2}
-\bar g_{tt}\bar g_{\varphi\varphi}
=\Omega^2\Delta\sin^2\theta$,
we obtain
\begin{equation}\label{VZRadius02}
\widetilde r(r,\theta)
=
\frac{
\mathcal A(r,\theta)\sin\theta
}{
\rho^2\sqrt{\Delta}
},
\qquad
r>r_+,\quad 0<\theta<\pi.
\end{equation}
The symmetry axis is treated by a
continuous limit.
At large radius,
$\widetilde r/(r\sin\theta)\rightarrow1$,
recovering the cylindrical radius of
flat space.
In the nonrotating limit,
\[
\widetilde r
=
\frac{r\sin\theta}{\sqrt{1-2M/r}}.
\]
The geometric construction is defined
outside the horizon, including the
ergoregion where static observers cannot
exist but ZAMOs remain timelike.

\begin{figure}[H]
\centering
\includegraphics[width=\linewidth]
{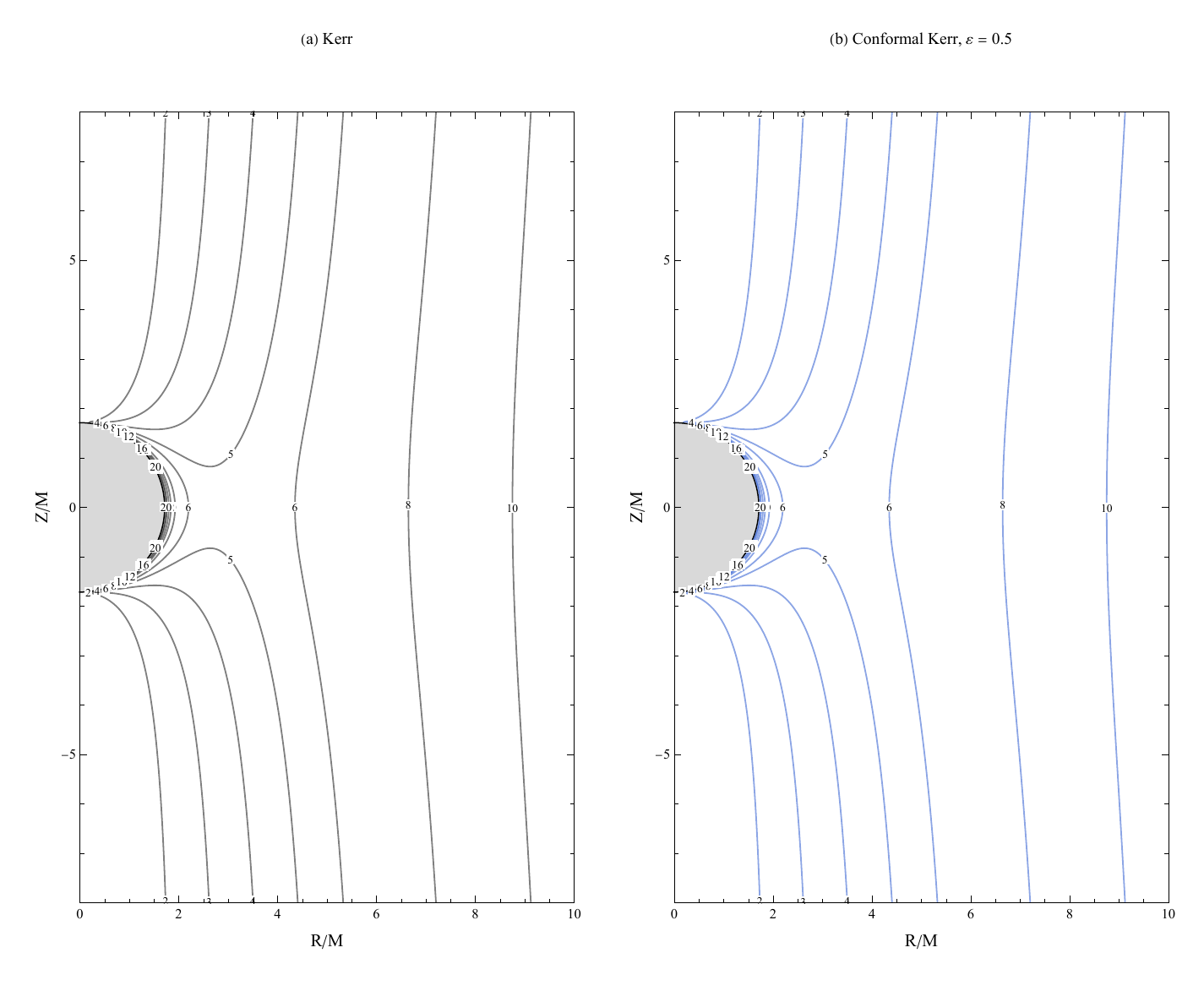}
\caption{
Level curves of the dimensionless
ZAMO-based radius of gyration
$\widetilde r/M$ for $a/M=0.7$.
The left panel shows Kerr and the right
panel shows conformal Kerr with
$\varepsilon=0.5$.
Both panels use the same contour levels,
$\widetilde r/M=2,3,4,5,6,8,10,12,16,20$.
The plotting coordinates are
$R/M=(r/M)\sin\theta$ and
$Z/M=(r/M)\cos\theta$; they are coordinate
labels, not proper distances.
The shaded region marks $r\leq r_+$.
A narrow exterior buffer
$r-r_+<0.02M$ is omitted from the
contour calculation.
The two contour families coincide
exactly by conformal invariance.
}
\label{PlotVonZieple01}
\end{figure}

Figure~\ref{PlotVonZieple01} illustrates
the departure of these geometric contours
from their asymptotic cylindrical form.
The bending near the black hole is
present in Kerr as well as in conformal
Kerr. It cannot be attributed to an
additional deformation-dependent
contraction or distortion of this
particular radius.
The plotted contours remain reflection
symmetric even though the conformal
factor itself need not possess
equatorial reflection symmetry.

This equality concerns a metric ratio
at fixed coordinates. It does not imply
equality of proper distances, proper
areas, or the equilibrium structure of
a material disk.

To distinguish the geometric construction
from fluid von Zeipel surfaces, consider
a stationary, axisymmetric, circular
perfect-fluid flow with
\[
u^\mu
=
u^t(1,0,0,\Omega_{\rm f}),
\qquad
\ell
\equiv
-\frac{u_\varphi}{u_t}
=
\frac{\widetilde L}{\widetilde E}.
\]
Here, $\ell$ is an angular-momentum-to-energy
ratio and is distinct from
$\widetilde L=u_\varphi$.
Its relation to the fluid angular
velocity is
\begin{equation}\label{eq:VZ-fluid-rotation}
\ell
=
-\frac{
\bar g_{t\varphi}
+\Omega_{\rm f}\bar g_{\varphi\varphi}
}{
\bar g_{tt}
+\Omega_{\rm f}\bar g_{t\varphi}
}.
\end{equation}
For a barotropic fluid, the circular
Euler equation is
\begin{equation}\label{eq:VZ-fluid-Euler}
\frac{\partial_i p}{e+p}
=
-\partial_i\ln|u_t|
+
\frac{
\Omega_{\rm f}\partial_i\ell
}{
1-\Omega_{\rm f}\ell
},
\qquad i\in\{r,\theta\},
\end{equation}
where $p$ is the pressure and $e$ is
the comoving total energy density.
Its integrability imposes a relation
between the rotation variables,
commonly expressed locally as a
rotation law $\ell=\ell(\Omega_{\rm f})$.
The corresponding constant-rotation
surfaces are not, in general, pressure
equipotentials.

A fluid von Zeipel parameter is often
introduced through
$\mathcal R_{\rm f}^{\,2}
=\ell/\Omega_{\rm f}$.
In a rotating spacetime, this quantity
must not be identified automatically
with the geometric $\widetilde r^{\,2}$
in Eq.~\eqref{VZRadius01}.
Determining fluid equipotentials requires
an equation of state, a rotation law,
and appropriate boundary conditions
in addition to the metric.

The present figure therefore represents
only geometric radius-of-gyration
contours. It does not establish fluid
equilibrium, pressure distributions,
or hydrodynamic stability.
Those questions require a separate
solution of the fluid equations.

\FloatBarrier
\endgroup
\section{Summary and conclusions}\label{SaC}

\begingroup

We investigated rotational diagnostics,
timelike circular orbits, and thermal
disk properties in the parity-violating
conformal-Kerr spacetime.
The geometry is an exact vacuum solution
of the transformed gravitational theory,
whereas the accretion calculation uses
a prescribed-background thin-disk
approximation.
These two levels of description must
be distinguished.
The conformal-Kerr solution and its
off-equatorial timelike circular orbits
were introduced previously; the present
work connects the stable orbital surface
to a specified thermal energy-balance
model and examines its consistency.

Throughout the calculation, the seed
Pontryagin invariant
$\mathcal P(r,\theta;M,a)$ was treated
as a position-dependent curvature
function. The deformation was specified
by $\varepsilon=\alpha/(M\Lambda)^4$,
rather than by assigning independent
constant values to $\mathcal P$.
Metric derivatives were evaluated before
restricting the geometry to a plane
or an orbital surface.

Several rotational quantities obey
exact conformal identities.
The ZAMO angular velocity
$\omega=-\bar g_{t\varphi}/
\bar g_{\varphi\varphi}$
is identical to its Kerr value at the
same coordinates and fixed $M,a$.
Similarly, the ZAMO-based radius of
gyration and its coordinate contours
are conformally invariant.
Neither quantity provides a
deformation-dependent difference in
the comparisons made here.
Their invariance does not imply equality
of proper distances or of the dynamics
of massive particles.

Static-observer gyroscope precession
behaves differently.
For the precession prescription employed
here, its coordinate components scale
as $\Omega^{-1}$ and its locally
measured magnitude scales as
$\Omega^{-1/2}$ relative to Kerr.
It can therefore be enhanced or
suppressed off the equatorial plane,
depending on the local conformal factor.
On the equator, where $\Omega=1$,
the precession agrees with Kerr.
The static-observer domain ends at
the stationary-limit surface, whose
coordinate location is unchanged by
a regular positive conformal factor.
The limiting divergence of this
precession must not be interpreted
as a displaced event horizon or a
curvature singularity.

For massive particles, both radial
and polar equilibrium conditions were
imposed to construct the prograde
circular-orbit branch connected
continuously to Kerr.
Stability was evaluated using the
full fixed-energy, fixed-angular-momentum
radial--polar Hessian, including its
mixed derivative and the appropriate
kinetic metric factors.
The ISCO used here is the first loss
of meridional stability encountered
when following the outer connected
stable branch inward.
This definition does not require
the absence of disconnected stable
orbital bands farther inward.

Reversing the deformation coupling
reflects the corresponding orbital
surface across the equatorial plane:
$\theta_{\rm d}(r;-\varepsilon)
=\pi-\theta_{\rm d}(r;\varepsilon)$.
The signed displacement
$\Delta\theta_{\rm d}
=\theta_{\rm d}-\pi/2$
therefore reveals the direction of
the reflection asymmetry relative
to the adopted orientation.
By contrast, the corresponding orbital
frequencies, energies, angular momenta,
and stability boundaries remain unchanged
under coupling reversal.
Under identical accretion conditions
and the adopted symmetric emission
prescription, the local flux,
effective temperature, and emitted
Killing-energy profiles are likewise
even under $\varepsilon\rightarrow-\varepsilon$.
They respond to the deformation but
do not determine its sign.
The signed displacement and the thermal
changes therefore describe distinct
aspects of the same deformation;
neither alone establishes an
observational detection of parity
violation.

For $a/M=0.7$, the Kerr limit gives
$r_{\rm ISCO}/M\simeq3.393128470$.
At $\varepsilon=0.5$, the boundary
moves to
$r_{\rm ISCO}/M\simeq3.415523$,
an increase of approximately $0.660\%$,
and the orbital polar angle becomes
$\theta_{\rm ISCO}\simeq89.086784^\circ$.
The corresponding specific energy
increases from approximately
$0.896395272$ to $0.896685710$.
Consequently, the binding-energy
diagnostic
$\eta_{\rm bind}=1-\widetilde E_{\rm ISCO}$
decreases from $0.103604728$ to
$0.103314290$, a relative reduction
of approximately $0.2803\%$.
This diagnostic is an available
orbital-energy budget and is not,
by itself, an efficiency inferred
from radiation escaping to a
distant observer.

The effective-potential analysis
retains the two-dimensional
$(r,\theta)$ dependence.
Potential slices were evaluated
with the conserved quantities held
fixed at those of specified reference
orbits.
Their extrema illustrate local
equilibrium but do not independently
locate marginal stability.
Likewise, the radial profiles of
circular-orbit energy and angular
momentum do not by themselves
describe dissipative infall.

The thermal calculation was formulated
on the curved orbital surface
$\theta=\theta_{\rm d}(r)$.
Its induced radial component contains
the contribution
$\bar g_{\theta\theta}
(d\theta_{\rm d}/dr)^2$,
and the flux law uses the induced
worldvolume measure rather than the
four-dimensional metric determinant.
Under stationary, axisymmetric,
slow-inflow, radiatively efficient,
and zero-inner-torque assumptions,
the energy and angular-momentum
balance equations determine the
local one-face thermal flux.

For the sampled couplings at
$a/M=0.7$, the flux maximum moves
slightly outward and decreases.
Between Kerr and $\varepsilon=0.5$,
the peak position changes from
$r/M\simeq5.22210$ to $5.24495$,
while the peak normalized flux
decreases from
$8.94848\times10^{-5}$ to
$8.86172\times10^{-5}$,
approximately $0.970\%$.
This change reflects the combined
effects of the orbital profiles,
their derivatives, the inner boundary,
and the curved-surface measure;
it cannot be attributed to the
ISCO shift alone.

For the illustrative normalization
$M_{\rm phys}=10M_\odot$ and
$\dot M=10^{18}\,{\rm g\,s^{-1}}$,
the maximum effective temperature
decreases from approximately
$5.05014\times10^6\,{\rm K}$ to
$5.03785\times10^6\,{\rm K}$,
a reduction of approximately $0.243\%$.
The emitted Killing-energy distribution
also exhibits a small outward movement
of its maximum, from
$r/M\simeq9.44216$ to $9.46922$.
Its peak normalized value decreases
from approximately $0.0428168$ to
$0.0427282$, or about $0.207\%$.
These trends apply to the specified
spin, couplings, and disk closure;
they are not universal monotonic
predictions for every parameter
choice.

The numerical checks include Kerr
recovery, circular-orbit equilibrium,
coupled stability, flux positivity,
the zero-torque boundary condition,
and integrated energy accounting.
With the orbital and inner-boundary
calculations held fixed, doubling
the thermal integration grid changed
the flux by less than
$3.1\times10^{-9}$ of its maximum
over the tested interval.
For an outer integration radius
$R/M=1000$, the finite-radius
energy-budget discrepancy was below
$6.4\times10^{-12}$ in units of
the supplied rest-mass energy rate.
These checks support numerical
consistency within the adopted
approximation; they do not quantify
all physical modeling uncertainties.

Several limitations remain.
The disk construction does not solve
the vertical structure, optical depth,
viscous inflow, or transition to
plunging motion.
It assumes negligible self-gravity,
backreaction, advective heat transport,
external torques, and mechanical
outflows.
Minimal matter coupling to the
physical metric is adopted for the
test-particle description, but the
absence of additional vacuum
Ostrogradsky degrees of freedom
does not establish the consistency
of arbitrary matter couplings or
the stability of the full
matter-coupled system.

Furthermore, the thermal profiles
describe locally emitted flux and
an emitted Killing-energy budget.
They do not include an atmosphere
color correction, photon capture,
returning radiation, or an
observer-dependent transfer function.
No observational data were fitted,
and the calculation does not establish
detectability or a mechanism for
relativistic jet production.
The geometric radius-of-gyration
contours likewise do not constitute
a solution for fluid equipotentials
or hydrodynamic stability.

The resulting picture is therefore
selective: some metric ratios remain
exactly Kerr-like, while the stable
massive-particle orbit surface and
the associated conditional thermal
profiles change.
A natural extension is to combine
a more complete fluid and atmosphere
model with radiation transfer and
parameter-degeneracy analysis.
Such calculations are required to
determine whether the emitted
differences identified here lead
to distinguishable observational
signatures.

\endgroup

\begin{acknowledgments}
The authors acknowledge the use of ChatGPT
(OpenAI, GPT-6 Astra) to assist in developing and refining
the numerical codes and improving the language and clarity
of the manuscript. All AI-assisted material was reviewed
and verified by the authors, who take full responsibility
for the content and results presented.
\end{acknowledgments}

\bibliographystyle{unsrt}
\bibliography{refs}

\end{document}